\documentclass[aps,preprint,nofootinbib,floatfix]{revtex4-2}
\usepackage[utf8]{inputenc}

\usepackage[title]{appendix}
\usepackage[colorlinks,
linkcolor=blue,
filecolor=blue,
anchorcolor=blue,
urlcolor=blue,
citecolor=blue,
bookmarks=false,
]{hyperref}
\usepackage{graphicx}
\usepackage{amssymb}
\usepackage{amsmath}
\usepackage{bm}
\usepackage{dsfont}
\usepackage{booktabs}
\usepackage{xcolor}
\allowdisplaybreaks[4]
\begin{document}
\title{Polarization transfer in two-body nonleptonic weak decays of spin-1/2 baryons}
\author{Feng-Zhi Chen}
\author{Quanyi Ding}
\author{Fanrong Xu}
\email{fanrongxu@jnu.edu.cn}
\affiliation{\it Department of Physics, College of Physics $\&$ Optoelectronic Engineering, Jinan University, Guangzhou 510632, P.R. China}

\begin{abstract}
We study the polarization transfer in the nonleptonic two-body decays of a polarized spin-$1/2$ baryon, $A\to B\,C$, where the daughter baryon $B$ has spin $1/2$ or $3/2$ and the meson $C$ is pseudoscalar or vector. Treating the parent polarization as a known input, we use the Jacob--Wick helicity formalism and spin-density matrices to derive the daughter-baryon polarization and, for vector-meson channels, the meson polarization. We cover the four decay classes $\frac12^+\to\frac12^++0^-$, $\frac12^+\to\frac12^++1^-$, $\frac12^+\to\frac32^++0^-$, and $\frac12^+\to\frac32^++1^-$, expressing every observable through the decay parameters of the channel, which reduce to the Lee--Yang parameters $\alpha$, $\beta$, $\gamma$ in the spin-$1/2$ pseudoscalar mode. We show that the unit-sphere relation $\alpha^2+\beta^2+\gamma^2=1$ is a consequence of having only two independent helicity amplitudes, so it holds in both pseudoscalar modes but not, in general, in the vector-meson modes. For the spin-$3/2$ daughter baryon we also provide the rank-2 (quadrupole) and rank-3 (octupole) polarization. Evaluating the helicity amplitudes from a partial-wave form-factor parametrization of the decay vertex completes the chain from the underlying couplings to the observable final-state polarization; all sign and phase conventions are stated explicitly.
\end{abstract}

\maketitle
\newpage

\section{Introduction}
\label{sec:intro}

We study the two-body nonleptonic weak decay of a spin-$1/2$ baryon $A\to B\,C$, where the daughter $B$ is a spin-$1/2$ or spin-$3/2$ baryon and the meson $C$ is a spin-$0$ pseudoscalar or a spin-$1$ vector. Our aim is to determine, for a polarized parent $A$, the polarization of the final-state baryon and, when present, vector meson.

Experimentally, parent baryons are, in general, polarized. For instance, sizable $\Lambda$ polarization was observed in unpolarized proton--nucleus collisions already in the 1970s~\cite{Bunce:1976}, and polarized, spin-entangled $\Lambda\bar\Lambda$ pairs are likewise produced in $e^+e^-$ annihilation at BESIII~\cite{BESIII:2019,BESIII:2022}. One is therefore usually confronted with the decay of a polarized parent baryon, whose angular distribution depends explicitly on the polarization $\vec{P}_A$, as for the benchmark decay $\Lambda\to p\pi^-$, where
\begin{equation}\label{eq:intro-dG}
\frac{d\Gamma}{d\cos\theta}\propto 1+\alpha_\Lambda\,P_\Lambda\cos\theta\,,
\end{equation}
with $\theta$ the angle between the proton momentum and the polarization direction, $\alpha_\Lambda$ the Lee--Yang asymmetry parameter~\cite{Lee:1957qs}, and $P_\Lambda$ the magnitude of $\vec{P}_A$. Since $\alpha_\Lambda$ and $P_\Lambda$ enter only through their product, disentangling them requires the joint angular distribution of both hyperons, as analyzed by BESIII~\cite{BESIII:2019,BESIII:2022} for entangled $J/\psi\to\Lambda\bar\Lambda$ decays.

In this work we take the opposite, predictive viewpoint: we treat $\vec{P}_A$ as known and ask how it is transferred to the daughter baryon $B$ (and, when present, the vector meson $C$). This program is not merely of formal interest: for a stable daughter baryon it is the only way to determine the polarization produced in the decay. Take the $\Lambda$ hyperon as an example: its polarization is reconstructed from the angular distribution of the dominant parity-violating mode $\Lambda\to p\pi^-$, but the same $\Lambda$ also decays through other channels, notably $\Lambda\to n\pi^0$. Once its polarization is known from $p\pi^-$, one can predict the polarization of the neutron produced in the $n\pi^0$ mode. The neutron, stable on detector scales and free of any self-analyzing weak decay, cannot have its polarization read off from an angular distribution, so such a prediction is the only means of accessing it; the same logic applies to any final-state particle in a channel for which no self-analyzing decay is available. This ability to propagate a polarization, calibrated in one measurable channel, onto the otherwise inaccessible final states of another channel is of considerable experimental value, e.g. for the characterization of polarized neutron or hyperon samples.

For the simplest channel $\frac{1}{2}^+\to\frac{1}{2}^++0^-$, the components of the daughter-baryon polarization vector naturally bring in the familiar Lee--Yang parameters $\alpha$, $\beta$, $\gamma$~\cite{Lee:1957qs}, which here play the role of transfer coefficients. For the other three decay classes, the same definition yields the corresponding analogue parameters. Since the four classes $\frac{1}{2}^+\to\frac{1}{2}^++0^-$, $\frac{1}{2}^+\to\frac{1}{2}^++1^-$, $\frac{1}{2}^+\to\frac{3}{2}^++0^-$, and $\frac{1}{2}^+\to\frac{3}{2}^++1^-$ involve two, four, two, and six independent helicity amplitudes, respectively, the constraint $\alpha^2+\beta^2+\gamma^2=1$ holds for the two pseudoscalar modes (including the $\frac{1}{2}^+\to\frac{3}{2}^++0^-$ case) but is no longer satisfied, in general, by the two vector-meson modes, whose richer helicity structure admits more independent parameters.

We work in the Jacob--Wick helicity formalism~\cite{Jacob:1959at}, with the helicity amplitudes obtained from a partial-wave form-factor parametrization of the decay vertex. We state the helicity, spin-density-matrix, and polarization-axis conventions explicitly, because the sign and phase conventions in the literature differ, for example in Refs.~\cite{Cheng:1996cs,Cheng:2018hwl,Geng:2023pkr,Geng:2025wfi,Cheng:2024lsn,Cheng:2025oyr}, and must be fixed for the predicted polarization to be meaningful. When the meson is a vector, we also give its polarization vector. For the spin-$3/2$ daughter baryon the vector polarization is not a complete description of its spin state, and we therefore also provide the quadrupole (rank-2) and octupole (rank-3) polarization.

The paper is organized as follows. Section~\ref{sec:JW} reviews the Jacob--Wick helicity formalism; Sec.~\ref{sec:obs} introduces the spin-density-matrix formalism and the relevant observables; Sec.~\ref{sec:LY} presents our main results for the four channels, expressing the helicity amplitudes in terms of the partial-wave form factors. We conclude in Sec.~\ref{sec:con}. App.~\ref{app:dm} collects the explicit construction of the reduced spin-density matrices and the two-component spinors, App.~\ref{app:subspace} justifies the reduction of the spin-$3/2$ operators, and App.~\ref{app:quadrupole} collects the quadrupole (rank-2) and octupole (rank-3) polarization of the spin-$3/2$ daughter baryon.

\section{Jacob--Wick helicity amplitude expansion}
\label{sec:JW}

\begin{figure}[htbp]
	\centering
	\includegraphics[width=0.75\textwidth]{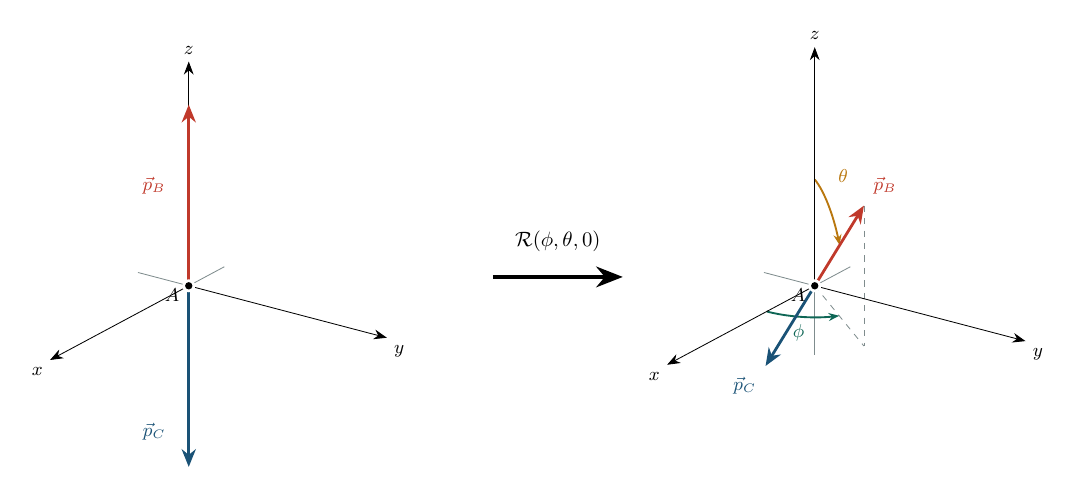}
	\vspace{-0.6cm}
	\caption{\small Left: Two-particle final state in a reference frame in which $B$ moves along the $+z$ axis and $C$ moves along the $-z$ axis. Right: Two-particle final state at an arbitrary $(\theta,\phi)$ direction. \label{fig:rot}}
\end{figure}

Let us consider a two-body decay $A\to B+C$ in the rest frame of the parent particle $A$. In this frame the direction of $B$ (and likewise that of $C$, since $\vec{p}_C=-\vec{p}_B$) is completely specified by a polar angle $\theta$ and an azimuthal angle $\phi$. The helicity-amplitude formalism provides a convenient framework for deriving the observables relevant to polarized two-body baryon decays \cite{Jacob:1959at,Haber:1994pe,Chung:1997jn,Chung:2007nn}. The two-particle final state at an arbitrary direction can be constructed by first writing a state in a reference frame, and then rotating it into the $(\theta,\phi)$ direction (see Fig.~\ref{fig:rot}),
\begin{align}\label{eq:geo}
\vert{}\theta,\phi,\lambda_B,\lambda_C\rangle = \mathcal{R}(\phi,\theta,0)\,\vert{}0,0,\lambda_B,\lambda_C\rangle\,,
\end{align}
where the rotation operator is defined as
\begin{align}
\mathcal{R}(\alpha,\beta,\gamma) = e^{-i\alpha J_z}e^{-i\beta J_y}e^{-i\gamma J_z}\,,
\end{align}
with $J_y$ and $J_z$ being the components of the total angular momentum, and $\alpha$, $\beta$, $\gamma$ being the three Euler angles. 
In Eq.~\eqref{eq:geo}, we identify $\alpha=\phi$ and $\beta=\theta$, so that the first two Euler rotations orient the reference configuration along the direction $(\theta,\phi)$, and set $\gamma=0$ following the Jacob--Wick convention. A rotation about the final $z$ axis leaves the momentum direction unchanged but multiplies a helicity state by the phase $\exp[-i(\lambda_B-\lambda_C)\gamma]$, which is not common to all amplitudes; choosing $\gamma=0$ therefore fixes a nontrivial phase convention rather than removing a universal overall phase. 

The state $\vert{}0,0,\lambda_B,\lambda_C\rangle$ in Eq.~\eqref{eq:geo} denotes the two-particle final state (with helicities $\lambda_B$ and $\lambda_C$) in which particle $B$ moves along the $+z$ axis and particle $C$ moves along the $-z$ axis. Its partial-wave expansion over eigenstates of total angular momentum $J$ reads
\begin{align}\label{eq:link}
\vert{}0,0,\lambda_B,\lambda_C\rangle = \sum_{J}\sqrt{\frac{2J+1}{4\pi}}\;\vert{}J,\lambda,\lambda_B,\lambda_C\rangle\,,
\end{align}
where the spin projection of the two-particle helicity state along the $z$ axis is $\lambda=\lambda_B-\lambda_C$. Since $\vert{}J,\lambda,\lambda_B,\lambda_C\rangle$ exists only for $|\lambda|\leq J$, angular momentum conservation ($J=J_A$) requires $|\lambda|\leq J_A$ for any nonzero amplitude. 

Substituting Eq.~\eqref{eq:link} into Eq.~\eqref{eq:geo} and inserting the completeness relation yields
\begin{align}\label{eq:Rot}
\vert{}\theta,\phi,\lambda_B,\lambda_C\rangle
&= \sum_{J}\sum_{J', M_{J'}} \sqrt{\frac{2J+1}{4\pi}}\,\vert{}J',M_{J'},\lambda_B,\lambda_C\rangle\langle J',M_{J'},\lambda_B,\lambda_C\vert{}\mathcal{R}(\phi,\theta,0)\vert{}J,\lambda,\lambda_B,\lambda_C\rangle \notag\\
&= \sum_{J, M_J} \sqrt{\frac{2J+1}{4\pi}}\,D^{J}_{M_J,\lambda}(\phi,\theta,0)\,\vert{}J,M_J,\lambda_B,\lambda_C\rangle\,,
\end{align}
where in the last step we used that the rotation operator is diagonal in $J$ (the matrix element is proportional to $\delta_{JJ'}$), so that the $J'$ sum collapses to $J'=J$. The Wigner $D$-function is defined as
\begin{align}\label{eq:WignerD}
D^{J}_{M_J,\lambda}(\phi,\theta,0) \equiv \langle J,M_J,\lambda_B,\lambda_C\vert{}\mathcal{R}(\phi,\theta,0)\vert{}J,\lambda,\lambda_B,\lambda_C\rangle\,,
\end{align}
which can be factorized into an explicit $\phi$-dependent phase and the Wigner  $d$-function,
\begin{align}
D^{J}_{M_J,\lambda}(\phi,\theta,0) = e^{-i M_J\phi}\,d^{J}_{M_J,\lambda}(\theta)\,.
\end{align}

With these expressions at hand, the transition amplitude from an initial state $\vert{}J_A,\lambda_A\rangle$ to the final state $\vert{}\theta,\phi,\lambda_B,\lambda_C\rangle$ can be written as
\begin{align}\label{eq:sumM}
\mathcal{M}
&=\langle\theta,\phi,\lambda_B,\lambda_C\vert\mathcal{T}\vert J_A,\lambda_A\rangle\notag\\
&=\sum_{J, M_J}\sqrt{\frac{2J+1}{4\pi}}\,D^{J*}_{M_J,\lambda}(\phi,\theta,0)\,\langle J,M_J,\lambda_B,\lambda_C\vert\mathcal{T}\vert J_A,\lambda_A\rangle\,.
\end{align}
By angular momentum conservation, the rotational invariance of the transition operator $\mathcal{T}$ implies that the matrix element $\langle J,M_J,\lambda_B,\lambda_C\vert\mathcal{T}\vert J_A,\lambda_A\rangle$ is non-zero only when $J=J_A$ and $M_J=\lambda_A$ and, moreover, is independent of the projection $\lambda_A$. The sum in Eq.~\eqref{eq:sumM} then collapses into a single term, yielding the standard Jacob--Wick expansion formula,
\begin{align}\label{eq:amplitudeM}
\mathcal{M}
&=\sqrt{\frac{2J_A+1}{4\pi}}\,
D^{J_A*}_{\lambda_A,\lambda}(\phi,\theta,0)\,
\langle J_A,\lambda_A,\lambda_B,\lambda_C\vert\mathcal{T}\vert J_A,\lambda_A\rangle
\notag\\
&=\sqrt{\frac{2J_A+1}{4\pi}}\,
e^{i\lambda_A\phi}\,
d^{J_A}_{\lambda_A,\lambda}(\theta)\,
H_{\lambda_B,\lambda_C}\,,
\end{align}
where, since by rotational invariance the surviving matrix element is independent of the projection $\lambda_A$, we define the reduced helicity amplitude as
\begin{align}
H_{\lambda_B,\lambda_C} \equiv \langle J_A, \lambda, \lambda_B, \lambda_C \vert \mathcal{T} \vert J_A, \lambda \rangle\,.
\end{align}
Angular-momentum conservation selects $J=J_A$ and $M_J=\lambda_A$ but does not in general require $\lambda_A=\lambda$. The two projections are connected by the Wigner function $d^{J_A}_{\lambda_A,\lambda}(\theta)$, and they coincide in the reference configuration $\theta=0$, where $d^J_{mm'}(0)=\delta_{mm'}$. The reduced helicity amplitude $H_{\lambda_B,\lambda_C}$ depends only on the final-state helicities.

\section{Observables}
\label{sec:obs}

Suppose that in the two-body decay $A\to B+C$ the spin-density matrix of the parent particle $A$ is $\rho_A$. The density matrix of the final state is then given by
\begin{equation}
\rho_{BC}=\mathcal{M}\,\rho_A\,\mathcal{M}^\dagger\,.
\end{equation}
Accordingly, the differential decay width for $A\to B+C$ (equivalently the angular distribution) is given by
\begin{align}\label{eq:diff}
\frac{d\Gamma}{d\Omega}
&=\frac{\lvert\vec{p}_B\rvert}{32\pi^2 m_A^2}\,\mathrm{Tr}(\rho_{BC})\notag\\
&=\frac{\lvert\vec{p}_B\rvert}{32\pi^2 m_A^2}\sum_{\lambda_A,\lambda'_A}\sum_{\lambda_B,\lambda_C}(\rho_A)_{\lambda_A,\lambda'_A}\,\mathcal{M}_{\lambda_B,\lambda_C;\lambda_A}\,\mathcal{M}^*_{\lambda_B,\lambda_C;\lambda'_A}\,,
\end{align}
where $\lvert\vec{p}_B\rvert=\lambda^{1/2}(m_A^2,m_B^2,m_C^2)/(2m_A)$ is the magnitude of the three-momentum of $B$, with the K\"all\'en function $\lambda(x,y,z)=x^2+y^2+z^2-2xy-2xz-2yz$, and the solid angle is $d\Omega\equiv d(\cos\theta)\,d\phi$. If $A$ is unpolarized, one has
\begin{equation}
(\rho_A)_{\lambda_A,\lambda'_A}=\frac{1}{2J_A+1}\,\delta_{\lambda_A,\lambda'_A}\,,
\end{equation}
and Eq.~\eqref{eq:diff} reduces to the standard spin-averaged result
\begin{equation}
\frac{d\Gamma}{d\Omega}=\frac{\lvert\vec{p}_B\rvert}{32\pi^2 m_A^2}\left(\frac{1}{2J_A+1}\sum_{\lambda_A,\lambda_B,\lambda_C}\lvert\mathcal{M}_{\lambda_B,\lambda_C;\lambda_A}\rvert^2\right)\,.
\end{equation}

If a detector measures only one of the two final particles, say $B$ (or if we are interested in the spin-density matrix of $B$ alone), we must trace over all quantum states of particle $C$,
\begin{align}\label{eq:rhoB}
(\rho_B)_{\lambda_B,\lambda'_B}
&=\mathrm{Tr}_C(\rho_{BC})\notag\\
&=\sum_{\lambda_A,\lambda'_A}\sum_{\lambda_C}(\rho_A)_{\lambda_A,\lambda'_A}\,\mathcal{M}_{\lambda_B,\lambda_C;\lambda_A}\,\mathcal{M}^*_{\lambda'_B,\lambda_C;\lambda'_A}\,.
\end{align}
With the density matrix of a final particle at hand, its polarization vector is defined in the standard way~\cite{Fano:1957,Leader:2001,Ohlsen:1972,Lee:1957qs}. For a particle of spin $s$ with spin operator $\vec{S}$ and (reduced) density matrix $\rho$, the polarization vector is
\begin{equation}\label{eq:poldef}
\vec{P}=\frac{1}{s}\,\frac{\mathrm{Tr}(\vec{S}\,\rho)}{\mathrm{Tr}(\rho)}\,.
\end{equation}
Here the denominator $\mathrm{Tr}(\rho)$ is needed because the reduced density matrix $\rho_B$ of Eq.~\eqref{eq:rhoB} (or $\rho_C$) is not normalized to unity, and the factor $1/s$ ensures $|\vec{P}|\le1$. Applied to $B$ this gives the daughter-baryon polarization $\vec{P}_B$, and applied to a vector meson $C$ the polarization $\vec{P}_C$; the spin operators in each case are stated in the respective subsections of Sec.~\ref{sec:LY}.

\section{Angular distributions and polarization vectors}
\label{sec:LY}

\begin{figure}[bp]
	\centering
	\includegraphics[width=0.35\textwidth]{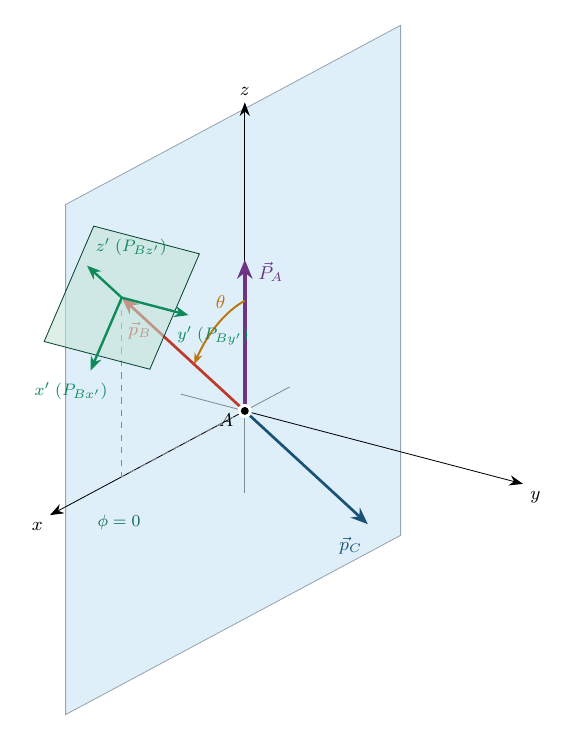}
	\vspace{-0.6cm}
	\caption{\small Definition of the helicity frame $(x',y',z')$ and the decomposition of the daughter baryon's polarization vector $\vec{P}_B$ into its longitudinal and transverse components. \label{fig:pol}}	
\end{figure}
	
In this section, we derive the polarization-transfer relations for the four two-body decay classes introduced in Sec.~\ref{sec:intro}: given a known parent polarization $\vec{P}_A$, we predict the daughter-baryon polarization $\vec{P}_B$ and, for the vector-meson channels, the vector-meson polarization $\vec{P}_C$. We choose the coordinate system such that the parent polarization vector $\vec{P}_A$ points along the $z$ axis, and the $x$ axis such that the daughter baryon $B$ is emitted in the $xz$ plane (i.e., with azimuthal angle $\phi=0$). The daughter baryon's polarization is then decomposed in its own helicity frame $(x',y',z')$, where $z'$ is along the momentum $\vec{p}_B$, $x'$ lies in the $xz$ (decay) plane, and $y'$ is perpendicular to it; the three components of $\vec{P}_B$ are thus the longitudinal ($z'$) and the two transverse ($x'$ and $y'$) polarizations, as illustrated in Fig.~\ref{fig:pol}. Observables expressed relative to the parent-polarization direction are independent of this arbitrary choice of azimuthal origin.

In what follows, the transition amplitude is written as the product of a Wigner $d$-function and a helicity amplitude $H_{\lambda_B,\lambda_C}$. The angle-independent geometric factor $\sqrt{(2J_A+1)/(4\pi)}$ appearing in the Jacob--Wick expansion, Eq.~\eqref{eq:amplitudeM}, is henceforth absorbed into the definition of $H_{\lambda_B,\lambda_C}$; since this factor is common to all amplitudes, it cancels identically in every angular distribution and in every polarization asymmetry. The same convention is adopted uniformly in all four subsections below. The parent spin-$1/2$ density matrix, with $\vec{P}_A$ aligned along the $z$ axis, is diagonal,
\begin{equation}\label{eq:rhoA}
\rho_A=\frac12(I+\vec{P}_A\cdot\vec{\sigma})
=\frac12
\begin{pmatrix}
1+P_A & 0\\[2pt]
0 & 1-P_A
\end{pmatrix}\,,
\end{equation}
where $\vec{\sigma}=(\sigma_x,\sigma_y,\sigma_z)$ denotes the vector of Pauli matrices and $P_A=\lvert\vec{P}_A\rvert$.

\subsection{$A(\frac{1}{2}^+)\to B(\frac{1}{2}^+)+C(0^-)$ decay}
\label{sub:120}

\subsubsection{Helicity Amplitude Form}

We begin with the simplest case, in which a spin-$1/2$ parent baryon $A$ decays into a spin-$1/2$ daughter baryon $B$ and a pseudoscalar meson $C$; concrete realizations are the hyperon decays $\Lambda\to p\pi^-$ and $\Xi^-\to\Lambda\pi^-$~\cite{Lee:1957qs,BESIII:2022}, as well as the singly Cabibbo-suppressed $\Lambda_c^+$ decays~\cite{Cheng:2018hwl}. Since $C$ is a pseudoscalar, the final density matrix coincides with that of the daughter baryon, $\rho_{BC}=\rho_B$. The reduced density matrix $\rho_B=\mathrm{Tr}_C(\rho_{BC})$, constructed from the Jacob--Wick amplitude, is given in App.~\ref{app:dm}; here we quote the resulting observables.

The differential decay width is
\begin{equation}
\frac{d\Gamma}{d\cos\theta}\propto\mathrm{Tr}(\rho_{BC})=\frac12\,\Sigma\left(1+\alpha\,P_A\cos\theta\right)\,,
\end{equation}
where $\Sigma\equiv\lvert H_{+1/2,0}\rvert^2+\lvert H_{-1/2,0}\rvert^2$ is the sum of the squared moduli of the helicity amplitudes, and
\begin{equation}\label{eq:alpha120}
\alpha=\frac{\lvert H_{+1/2,0}\rvert^2-\lvert H_{-1/2,0}\rvert^2}{\Sigma}
\end{equation}
is the up-down asymmetry parameter for the parent baryon, which coincides with the well-known Lee--Yang asymmetry parameter~\cite{Lee:1957qs} and measures the strength of parity violation.

The daughter-baryon polarization is $\vec{P}_B=\mathrm{Tr}(\vec{\sigma}\rho_B)/\mathrm{Tr}(\rho_B)$. Its longitudinal component is
\begin{equation}\label{eq:PBz}
P_{Bz'}=\frac{\mathrm{Tr}(\sigma_z\rho_B)}{\mathrm{Tr}(\rho_B)}=\frac{\alpha+P_A\cos\theta}{1+\alpha P_A\cos\theta}\,,
\end{equation}
which, as a function of $\cos\theta$, is monotonic: its derivative
\begin{equation}\label{eq:PBzmono}
\frac{dP_{Bz'}}{d(\cos\theta)}=\frac{P_A(1-\alpha^2)}{(1+\alpha P_A\cos\theta)^2}\ge 0
\end{equation}
is nonnegative for $\lvert\alpha\rvert\le 1$, so $P_{Bz'}$ reaches its maximum at $\cos\theta=1$, i.e.\ for a daughter baryon emitted along the parent polarization direction, where $P_{Bz'}^{\max}=(\alpha+P_A)/(1+\alpha P_A)$.

The two transverse components are
\begin{align}
P_{Bx'}&=\frac{\mathrm{Tr}(\sigma_x\rho_B)}{\mathrm{Tr}(\rho_B)}=\frac{-\gamma\,P_A\sin\theta}{1+\alpha P_A\cos\theta}\,,\label{eq:PBx}\\
P_{By'}&=\frac{\mathrm{Tr}(\sigma_y\rho_B)}{\mathrm{Tr}(\rho_B)}=\frac{\beta\,P_A\sin\theta}{1+\alpha P_A\cos\theta}\,,\label{eq:PBy}
\end{align}
where $\gamma$ and $\beta$ are the well-known Lee--Yang parameters~\cite{Lee:1957qs}
\begin{align}
\gamma&=\frac{2\,\mathrm{Re}(H_{+1/2,0} H_{-1/2,0}^*)}{\Sigma}\,,\label{eq:gamma120}\\
\beta&=\frac{2\,\mathrm{Im}(H_{+1/2,0} H_{-1/2,0}^*)}{\Sigma}\,.\label{eq:beta120}
\end{align}
The definitions above immediately imply the unit-sphere identity for the three Lee--Yang parameters
\begin{equation}
\alpha^2+\beta^2+\gamma^2=1\,.
\end{equation}

\subsubsection{Partial-wave Form}

To express these helicity amplitudes in terms of partial-wave form factors, we use the most general Lorentz-invariant matrix element for a spin-$1/2$ parent baryon decaying into a spin-$1/2$ daughter baryon and a pseudoscalar meson as~\citep{Cheng:2024lsn,Cheng:2025oyr}
\begin{equation}
\mathcal{A}=\bar{u}(p_B,\lambda_B)\,(A-B\gamma_5)\,u(p_A,\lambda_A)\,,
\end{equation}
where $A$ and $B$ are the form factors corresponding to $S$-wave parity-violating and $P$-wave parity-conserving amplitudes, respectively. Substituting the two-component spinors of App.~\ref{app:spinors} yields the helicity amplitudes
\begin{equation}\label{eq12:Hpm}
H_{\pm1/2,0}=\sqrt{Q_+}\,A\pm\sqrt{Q_-}\,B\,,
\end{equation}
where $Q_\pm=M_\pm^2-m_C^2=2m_A(E_B\pm m_B)$ with $M_\pm=m_A\pm m_B$.
Substituting these into Eqs.~\eqref{eq:alpha120},~\eqref{eq:beta120}, and~\eqref{eq:gamma120} gives the Lee--Yang parameters directly in terms of the form factors,
\begin{align}
\alpha = \frac{2 \kappa \text{Re}(A^* B)}{\vert A \vert^2 + \kappa^2 \vert B \vert^2}\,,\qquad \beta = \frac{2 \kappa \text{Im}(A^* B)}{\vert A \vert^2 + \kappa^2 \vert B \vert^2}\,,\qquad \gamma = \frac{\vert A \vert^2 - \kappa^2 \vert B \vert^2}{\vert A \vert^2 + \kappa^2 \vert B \vert^2}\,,
\end{align}
where 
\begin{align}
\kappa \equiv \frac{\vert{}\vec{p}_B\vert{}}{E_B + m_B} = \sqrt{\frac{E_B - m_B}{E_B + m_B}}=\sqrt{\frac{Q_-}{Q_+}}\,.
\end{align}
These reproduce the classic Lee--Yang relations \cite{Lee:1957qs}. A common overall phase of $A$ and $B$ is unobservable; rephasing one form factor changes the displayed signs of the interference parameters but leaves every physical observable unchanged when all definitions are transformed consistently.

\subsection{$A(\frac{1}{2}^+)\to B(\frac{1}{2}^+)+C(1^-)$ decay}
\label{sub:121}

\subsubsection{Helicity Amplitude Form}

We now turn to the decay of a spin-$1/2$ parent baryon into a spin-$1/2$ daughter baryon and a vector meson $C$; a concrete realization is the beauty-baryon decay $\Lambda_b^0\to\Lambda J/\psi$~\cite{Cheng:1996cs,LHCb:2013}. The final two-particle system now carries three vector-meson helicities $\lambda_C\in\{+1,0,-1\}$. Tracing $\rho_{BC}$ over $\lambda_C$ yields the daughter-baryon density matrix $\rho_B$, while tracing instead over the daughter helicities $\lambda_B$ yields the vector-meson density matrix $\rho_C$; both reduced matrices are constructed in App.~\ref{app:dm}.

The differential decay width for $A(\frac{1}{2}^+)\to B(\frac{1}{2}^+)+C(1^-)$ decay is proportional to the trace of $\rho_{BC}$,
\begin{equation}
\frac{d\Gamma}{d\cos\theta}\propto\mathrm{Tr}(\rho_{BC})=\frac12\,\Sigma\left(1+\alpha\,P_A\cos\theta\right)\,,
\end{equation}
where we have introduced the shorthand
\begin{equation}
\Sigma\equiv\lvert H_{+1/2,0}\rvert^2+\lvert H_{-1/2,-1}\rvert^2+\lvert H_{+1/2,+1}\rvert^2+\lvert H_{-1/2,0}\rvert^2
\end{equation}
for the sum of the squared moduli of the reduced helicity amplitudes, and defined the up-down asymmetry parameter for the parent baryon, the analogue of the Lee--Yang parameter $\alpha$ in $\frac{1}{2}^+\to\frac{1}{2}^++0^-$ decay,
\begin{equation}\label{eq:alpha121}
\alpha=\frac{\lvert H_{+1/2,0}\rvert^2+\lvert H_{-1/2,-1}\rvert^2-\lvert H_{+1/2,+1}\rvert^2-\lvert H_{-1/2,0}\rvert^2}{\Sigma}\,.
\end{equation}

Likewise, the daughter-baryon polarization in its helicity frame is $\vec{P}_B=\mathrm{Tr}(\vec{\sigma}\rho_B)/\mathrm{Tr}(\rho_B)$. The longitudinal component is
\begin{align}
P_{Bz'}&=\frac{\mathrm{Tr}(\sigma_z\rho_B)}{\mathrm{Tr}(\rho_B)}=\frac{\alpha_B+\eta\,P_A\cos\theta}{1+\alpha\,P_A\cos\theta}\,,\label{eq:PBz121}
\end{align}
which, apart from the previously defined $\alpha$, involves two further parameters. The first,
\begin{equation}\label{eq:alphaB}
\alpha_B=\frac{\lvert H_{+1/2,0}\rvert^2+\lvert H_{+1/2,+1}\rvert^2-\lvert H_{-1/2,0}\rvert^2-\lvert H_{-1/2,-1}\rvert^2}{\Sigma}\,,
\end{equation}
measures the net asymmetry between the $+\frac12$ and $-\frac12$ helicity states of the daughter baryon; the second,
\begin{equation}\label{eq:eta}
\eta=\frac{\lvert H_{+1/2,0}\rvert^2-\lvert H_{+1/2,+1}\rvert^2+\lvert H_{-1/2,0}\rvert^2-\lvert H_{-1/2,-1}\rvert^2}{\Sigma}\,,
\end{equation}
describes the longitudinal--transverse polarization asymmetry of the vector meson $C$, i.e.\ the excess of the longitudinal state ($\lambda_C=0$) over the transverse states ($\lambda_C=\pm1$). In contrast to the pseudoscalar channel, where $P_{Bz'}$ grows monotonically with $\cos\theta$ (cf.\ Eq.~\eqref{eq:PBzmono}), here
\begin{equation}
\frac{dP_{Bz'}}{d(\cos\theta)}=\frac{P_A\,(\eta-\alpha\,\alpha_B)}{(1+\alpha P_A\cos\theta)^2}
\end{equation}
has a sign fixed by $\eta-\alpha\,\alpha_B$, which is not constrained by $\lvert\alpha\rvert\le1$. The longitudinal polarization therefore remains monotonic in $\cos\theta$, but the direction of growth, and thus the endpoint of its extremum, depends on the relative sign of $\eta$ and $\alpha\,\alpha_B$.

The transverse components of the daughter-baryon polarization are determined by the off-diagonal density-matrix elements. The in-plane ($x'$) and out-of-plane ($y'$) components are separately given by
\begin{align}
P_{Bx'}
&=\frac{\mathrm{Tr}(\sigma_x\rho_B)}{\mathrm{Tr}(\rho_B)}=\frac{-\gamma_B\,P_A\sin\theta}{1+\alpha\,P_A\cos\theta}\,,\notag\\
P_{By'}
&=\frac{\mathrm{Tr}(\sigma_y\rho_B)}{\mathrm{Tr}(\rho_B)}=\frac{\beta_B\,P_A\sin\theta}{1+\alpha\,P_A\cos\theta}\,,
\end{align}
where we have defined the two parameters $\gamma_B$ and $\beta_B$, the analogues of the Lee--Yang parameters $\gamma$ and $\beta$ in $\frac{1}{2}^+\to\frac{1}{2}^++0^-$ decay,
\begin{align}
\gamma_B&=\frac{2\,\mathrm{Re}(H_{+1/2,0}H_{-1/2,0}^*)}{\Sigma}\,,\label{eq:gammaB}\\
\beta_B&=\frac{2\,\mathrm{Im}(H_{+1/2,0}H_{-1/2,0}^*)}{\Sigma}\,.\label{eq:betaB}
\end{align}

Having determined the daughter-baryon polarization, we turn to the polarization of the vector meson $C$. Its reduced density matrix $\rho_C=\mathrm{Tr}_B(\rho_{BC})$ is given in App.~\ref{app:dm}. The polarization vector of the vector meson is $\vec{P}_C=\mathrm{Tr}(\vec{S}_C\rho_C)/\mathrm{Tr}(\rho_C)$; in the helicity basis $\{\lvert+1\rangle,\lvert 0\rangle,\lvert-1\rangle\}$ the spin-$1$ operators are the $3\times3$ matrices
\begin{equation}
S_z=\begin{pmatrix}
1 & 0 & 0\\
0 & 0 & 0\\
0 & 0 & -1
\end{pmatrix}\,,\qquad
S_x=\frac{1}{\sqrt{2}}
\begin{pmatrix}
0 & 1 & 0\\
1 & 0 & 1\\
0 & 1 & 0
\end{pmatrix}\,,\qquad
S_y=\frac{1}{\sqrt{2}}
\begin{pmatrix}
0 & -i & 0\\
i & 0 & -i\\
0 & i & 0
\end{pmatrix}\,,
\end{equation}
which connect helicities differing by one unit, exactly as the Pauli matrices connect the two helicities of a spin-$1/2$ particle. The longitudinal component of $\vec{P}_C$ reads
\begin{align}
P_{Cz'}&=\frac{\mathrm{Tr}(S_z\rho_C)}{\mathrm{Tr}(\rho_C)}=\frac{\alpha_C+\eta_C\,P_A\cos\theta}{1+\alpha\,P_A\cos\theta}\,,\label{eq:PCz121}
\end{align}
with the two parameters
\begin{align}
\alpha_C&=\frac{\lvert H_{+1/2,+1}\rvert^2-\lvert H_{-1/2,-1}\rvert^2}{\Sigma}\,,\label{eq:alphaC}\\
\eta_C&=-\frac{\lvert H_{+1/2,+1}\rvert^2+\lvert H_{-1/2,-1}\rvert^2}{\Sigma}\,.\label{eq:etaC}
\end{align}
Here $\alpha_C$ measures the net helicity imbalance of the vector meson (the excess of $\lambda_C=+1$ over $\lambda_C=-1$), and $\eta_C$ is the (negative of the) total transverse-state weight, so that the longitudinal--transverse asymmetry of $C$ introduced in Eq.~\eqref{eq:eta} is related to it by $\eta=\eta_C+(\lvert H_{+1/2,0}\rvert^2+\lvert H_{-1/2,0}\rvert^2)/\Sigma$. The two transverse components of $\vec{P}_C$ are
\begin{align}
P_{Cx'}
&=\frac{\mathrm{Tr}(S_x\rho_C)}{\mathrm{Tr}(\rho_C)}=\frac{-\gamma_C\,P_A\sin\theta}{1+\alpha\,P_A\cos\theta}\,,\notag\\
P_{Cy'}
&=\frac{\mathrm{Tr}(S_y\rho_C)}{\mathrm{Tr}(\rho_C)}=\frac{\beta_C\,P_A\sin\theta}{1+\alpha\,P_A\cos\theta}\,,
\end{align}
with the two parameters
\begin{align}
\gamma_C&=\frac{\sqrt{2}\,\mathrm{Re}\bigl(H_{+1/2,+1}H_{+1/2,0}^*+H_{-1/2,0}H_{-1/2,-1}^*\bigr)}{\Sigma}\,,\label{eq:gammaC}\\
\beta_C&=\frac{\sqrt{2}\,\mathrm{Im}\bigl(H_{+1/2,+1}H_{+1/2,0}^*+H_{-1/2,0}H_{-1/2,-1}^*\bigr)}{\Sigma}\,.\label{eq:betaC}
\end{align}

Thus, given a known parent polarization, both the daughter-baryon and the vector-meson polarizations are unambiguously predicted, each through its own set of transfer coefficients $\{\alpha_B,\beta_B,\gamma_B\}$ and $\{\alpha_C,\beta_C,\gamma_C\}$ built from the same four helicity amplitudes.

Unlike the pseudoscalar channel, whose two independent helicity amplitudes normalize $\alpha_B,\beta_B,\gamma_B$ to unity, the present decay involves four, so these three parameters satisfy only the weaker bound
\begin{equation}
\alpha_B^2+\beta_B^2+\gamma_B^2\leq 1\,,
\end{equation}
with equality only when the transverse ($\lambda_C=\pm1$) helicity amplitudes vanish, reducing the decay to the two-amplitude structure characteristic of the pseudoscalar channel.

\subsubsection{Partial-wave Form}

To evaluate the helicity amplitudes in terms of form factors, we use the most general Lorentz-invariant matrix element for a spin-$1/2$ parent baryon decaying into a spin-$1/2$ daughter baryon and a vector meson~\citep{Cheng:1996cs},
\begin{equation}\label{eq:ampvec}
\mathcal{A}=\epsilon_\mu^*(p_C,\lambda_C)\,\bar{u}(p_B,\lambda_B)\left(A_1\,\gamma^\mu\gamma_5+A_2\,p_B^\mu\gamma_5+B_1\,\gamma^\mu+B_2\,p_B^\mu\right)u(p_A,\lambda_A)\,,
\end{equation}
where $\epsilon_\mu(p_C,\lambda_C)$ is the polarization vector of the vector meson, and $A_1$, $A_2$, $B_1$, and $B_2$ are form factors related to the $S$-, $P$-, and $D$-wave amplitudes by~\citep{Cheng:1996cs}
\begin{equation}\label{eq:pw121}
\begin{aligned}
S &= -A_1\,,\\
P_1 &= -\frac{\vert\vec{p}_C\vert}{E_C} \left( \frac{m_A + m_B}{E_B + m_B} B_1 + m_A B_2 \right)\,,\\
P_2 &= \frac{\vert\vec{p}_C\vert}{E_B + m_B} B_1\,,\\
D &= -\frac{\vert\vec{p}_C\vert^2}{E_C (E_B + m_B)} (A_1 - m_A A_2)\,.
\end{aligned}
\end{equation}
Here $|\vec p_C|=|\vec p_B|=\lambda^{1/2}(m_A^2,m_B^2,m_C^2)/(2m_A)$ is the magnitude of either daughter momentum in the rest frame of $A$, while $E_C=(m_A^2+m_C^2-m_B^2)/(2m_A)$ the energy of the vector meson.

In the rest frame of $A$, with $B$ emitted along the $+z$ axis and $C$ recoiling along $-z$, the polarization vectors of the vector meson for the three helicities read
\begin{equation}\label{eq:epspol}
\epsilon^\mu(p_C,0)=\frac{1}{m_C}\,(\vert\vec{p}_C\vert,\,0,\,0,\,-E_C)\,,\qquad
\epsilon^\mu(p_C,\pm1)=\frac{1}{\sqrt{2}}\,(0,\,\pm1,\,-i,\,0)\,.
\end{equation}
Substituting these polarization vectors and the two-component Dirac spinors of Eq.~\eqref{eq:spinors} into Eq.~\eqref{eq:ampvec}, with $\lambda\equiv\lambda_B-\lambda_C$ and the Wigner function connecting $\lambda$ to $\lambda_A$, yields the four independent helicity amplitudes
\begin{align}
H_{\pm1/2,0}&=\frac{1}{m_C}\left[\pm\sqrt{Q_+}\left(A_1M_{-}-\frac{A_2}{2}Q_-\right)+\sqrt{Q_-}\left(B_1M_{+}+\frac{B_2}{2}Q_+\right)\right]\,,\label{eq:H0}\\
H_{\pm1/2,\pm1}&= \mp\sqrt{2Q_+}A_1-\sqrt{2Q_-}B_1\,.\label{eq:Hpm}
\end{align}

Substituting the partial-wave relations of Eq.~\eqref{eq:pw121} into the helicity amplitudes and inserting the result into Eqs.~\eqref{eq:alpha121}, \eqref{eq:alphaB}, \eqref{eq:eta}, \eqref{eq:gammaB}, and \eqref{eq:betaB}, the five observables reduce to the compact form,
\begin{align}
\alpha  &=\frac{2E_C^2\,\mathrm{Re}\bigl[(S+D)^*P_1\bigr]+4m_C^2\,\mathrm{Re}\bigl(S^*P_2\bigr)}{2m_C^2\bigl(\lvert S\rvert^2+\lvert P_2\rvert^2\bigr)+E_C^2\bigl(\lvert S+D\rvert^2+\lvert P_1\rvert^2\bigr)}\,,\\
\eta   &=\frac{-2m_C^2\bigl(\lvert S\rvert^2+\lvert P_2\rvert^2\bigr)+E_C^2\bigl(\lvert S+D\rvert^2+\lvert P_1\rvert^2\bigr)}{2m_C^2\bigl(\lvert S\rvert^2+\lvert P_2\rvert^2\bigr)+E_C^2\bigl(\lvert S+D\rvert^2+\lvert P_1\rvert^2\bigr)}\,,\\
\alpha_B&=\frac{2E_C^2\,\mathrm{Re}\bigl[(S+D)^*P_1\bigr]-4m_C^2\,\mathrm{Re}\bigl(S^*P_2\bigr)}{2m_C^2\bigl(\lvert S\rvert^2+\lvert P_2\rvert^2\bigr)+E_C^2\bigl(\lvert S+D\rvert^2+\lvert P_1\rvert^2\bigr)}\,,\\
\beta_B  &=\frac{-2E_C^2\,\mathrm{Im}\bigl[(S+D)^*P_1\bigr]}{2m_C^2\bigl(\lvert S\rvert^2+\lvert P_2\rvert^2\bigr)+E_C^2\bigl(\lvert S+D\rvert^2+\lvert P_1\rvert^2\bigr)}\,,\\
\gamma_B &=\frac{E_C^2\bigl(\lvert P_1\rvert^2-\lvert S+D\rvert^2\bigr)}{2m_C^2\bigl(\lvert S\rvert^2+\lvert P_2\rvert^2\bigr)+E_C^2\bigl(\lvert S+D\rvert^2+\lvert P_1\rvert^2\bigr)}\,.
\end{align}
The vector-meson polarization parameters, obtained by inserting the same helicity amplitudes into Eqs.~\eqref{eq:alphaC}, \eqref{eq:etaC}, \eqref{eq:gammaC}, and \eqref{eq:betaC}, reduce to
\begin{align}
\alpha_C &=\frac{-4m_C^2\,\mathrm{Re}\bigl(S^*P_2\bigr)}{2m_C^2\bigl(\lvert S\rvert^2+\lvert P_2\rvert^2\bigr)+E_C^2\bigl(\lvert S+D\rvert^2+\lvert P_1\rvert^2\bigr)}\,,\label{eq:alphaCff}\\
\eta_C &=\frac{-2m_C^2\bigl(\lvert S\rvert^2+\lvert P_2\rvert^2\bigr)}{2m_C^2\bigl(\lvert S\rvert^2+\lvert P_2\rvert^2\bigr)+E_C^2\bigl(\lvert S+D\rvert^2+\lvert P_1\rvert^2\bigr)}\,,\label{eq:etaCff}\\
\gamma_C &= -\frac{2Q_+E_C}{m_C}\,\frac{\mathrm{Re}\bigl[(S-P_2)(S+D+P_1)^*+(S+D-P_1)(S+P_2)^*\bigr]}{2m_C^2\bigl(\lvert S\rvert^2+\lvert P_2\rvert^2\bigr)+E_C^2\bigl(\lvert S+D\rvert^2+\lvert P_1\rvert^2\bigr)}\,,\label{eq:gammaCff}\\
\beta_C &= -\frac{2Q_+E_C}{m_C}\,\frac{\mathrm{Im}\bigl[(S-P_2)(S+D+P_1)^*+(S+D-P_1)(S+P_2)^*\bigr]}{2m_C^2\bigl(\lvert S\rvert^2+\lvert P_2\rvert^2\bigr)+E_C^2\bigl(\lvert S+D\rvert^2+\lvert P_1\rvert^2\bigr)}\,,\label{eq:betaCff}
\end{align}
where $Q_+\equiv(m_A+m_B)^2-m_C^2$ as in Sec.~\ref{sub:120}.

\subsection{$A(\frac{1}{2}^+)\to B(\frac{3}{2}^+)+C(0^-)$ decay}
\label{sub:320}

\subsubsection{Helicity Amplitude Form}

We next consider a spin-$1/2$ parent decaying into a spin-$3/2$ daughter baryon and a pseudoscalar meson. A representative example is the charmed-baryon decay $\Omega_c^0\to\Omega^-\pi^+$~\cite{Zeng:2025}. As before, we align $\vec{P}_A$ along the $z$ axis and take $B$ to be emitted at angle $\theta$ in the $xz$ plane ($\phi=0$). Since $J_A=1/2$ and $\lambda_C=0$, only the $\lambda_B=\pm1/2$ helicities are allowed; the reduced density matrix $\rho_B$, given in App.~\ref{app:dm}, then has support only on the central $\pm1/2$ block, which is what allows the spin-$3/2$ polarization to be extracted from the central block alone, as done below.

The differential decay width is proportional to the trace of $\rho_{BC}$,
\begin{equation}
\frac{d\Gamma}{d\cos\theta}\propto\mathrm{Tr}(\rho_{BC})=\frac12\,\Sigma\left(1+\alpha\,P_A\cos\theta\right)\,,
\end{equation}
where $\Sigma\equiv\lvert H_{+1/2,0}\rvert^2+\lvert H_{-1/2,0}\rvert^2$ is the sum of the squared moduli of the helicity amplitudes, and
\begin{equation}\label{eq:alpha320}
\alpha=\frac{\lvert H_{+1/2,0}\rvert^2-\lvert H_{-1/2,0}\rvert^2}{\Sigma}
\end{equation}
is the up-down asymmetry parameter for the parent baryon.

The polarization vector of the spin-$3/2$ daughter baryon is $\vec{P}_B=\frac{2}{3}\,\mathrm{Tr}(\vec{S}\rho_B)/\mathrm{Tr}(\rho_B)$, where the factor $2/3$ normalizes the maximum polarization to unity and $\vec{S}$ is the spin-$3/2$ operator. Restricted to the central $\pm1/2$ subspace of $\rho_B$, the spin-$3/2$ operators reduce to $S_x\to\sigma_1$, $S_y\to\sigma_2$, and $S_z\to\frac12\sigma_3$, as shown in App.~\ref{app:subspace}. The longitudinal polarization is then
\begin{align}
P_{Bz'}
&=\frac{2}{3}\,\frac{\mathrm{Tr}(S_z\rho_B)}{\mathrm{Tr}(\rho_B)}=\frac13\,\frac{\alpha+P_A\cos\theta}{1+\alpha P_A\cos\theta}\,.
\end{align}
Up to the overall factor $\frac13$, this is the same function of $\cos\theta$ as in the $\frac{1}{2}^+\to\frac{1}{2}^++0^-$ channel, so the monotonic growth of Eq.~\eqref{eq:PBzmono} carries over unchanged: $P_{Bz'}$ increases with $\cos\theta$ and attains its maximum at $\cos\theta=1$. For the transverse components we define, in analogy with Eqs.~\eqref{eq:gamma120} and~\eqref{eq:beta120},
\begin{align}\label{eq:gamma320}
\gamma &\equiv\frac{2\,\mathrm{Re}(H_{+1/2,0}H_{-1/2,0}^*)}{\Sigma}\,,\\
\beta &\equiv\frac{2\,\mathrm{Im}(H_{+1/2,0}H_{-1/2,0}^*)}{\Sigma}\,,
\end{align}
which give
\begin{align}
P_{Bx'}
&=\frac{2}{3}\,\frac{\mathrm{Tr}(S_x\rho_B)}{\mathrm{Tr}(\rho_B)}=\frac{2}{3}\,\frac{-\gamma\,P_A\sin\theta}{1+\alpha P_A\cos\theta}\,,\\
P_{By'}
&=\frac{2}{3}\,\frac{\mathrm{Tr}(S_y\rho_B)}{\mathrm{Tr}(\rho_B)}=\frac{2}{3}\,\frac{\beta\,P_A\sin\theta}{1+\alpha P_A\cos\theta}\,.
\end{align}
Just as in the $A(\frac{1}{2}^+)\to B(\frac{1}{2}^+)+C(0^-)$ decay, the three parameters $\alpha$, $\beta$, and $\gamma$ in this decay depend only on the ratio of the two surviving amplitudes $H_{+1/2,0}$ and $H_{-1/2,0}$, so that the unit-sphere constraint holds identically,
\begin{equation}
\alpha^2+\beta^2+\gamma^2=1\,.
\end{equation}

\subsubsection{Partial-wave Form}

To evaluate these helicity amplitudes in terms of form factors, we use the most general on-shell covariant matrix element for a spin-$3/2$ daughter baryon and a pseudoscalar meson~\citep{Cheng:1996cs,Zeng:2025},
\begin{equation}
\mathcal{A}=\bar{u}_\mu(p_B,\lambda_B)\,p_C^\mu\,(C+D\gamma_5)\,u(p_A,\lambda_A)\,,
\end{equation}
where $p_C=p_A-p_B$ is the meson four-momentum, and $C$ and $D$ are the form factors corresponding to the $S$-wave parity-violating and $P$-wave parity-conserving amplitudes, respectively. Using the Rarita--Schwinger vector-spinor construction of App.~\ref{app:dm} together with the two-component spinors of App.~\ref{app:spinors}, one obtains
\begin{equation}\label{eq32:Hpm}
H_{\pm1/2,0}=\sqrt{\frac23}\,\frac{\lvert\vec{p}_B\rvert m_A}{m_B}\left[C\sqrt{Q_+}\mp D\sqrt{Q_-}\right],
\end{equation}
where $Q_\pm=2m_A(E_B\pm m_B)$ as in Sec.~\ref{sub:120}. The helicity amplitudes differ from those of Eq.~\eqref{eq12:Hpm} by the common prefactor $\sqrt{\frac23}\,\lvert\vec{p}_B\rvert m_A/m_B$ and by the overall sign of the $D$ term, the latter flipping the signs of $\alpha$ and $\beta$ (but not $\gamma$) relative to the $\frac{1}{2}^+\to\frac{1}{2}^++0^-$ channel; the form-factor results therefore read
\begin{align}
\alpha = \frac{-2 \kappa \text{Re}(C^* D)}{\vert C \vert^2 + \kappa^2 \vert D \vert^2}\,,\qquad \beta = \frac{-2 \kappa \text{Im}(C^* D)}{\vert C \vert^2 + \kappa^2 \vert D \vert^2}\,,\qquad \gamma = \frac{\vert C \vert^2 - \kappa^2 \vert D \vert^2}{\vert C \vert^2 + \kappa^2 \vert D \vert^2}\,,
\end{align}

\subsection{$A(\frac{1}{2}^+)\to B(\frac{3}{2}^+)+C(1^-)$ decay}
\label{sub:321}

\subsubsection{Helicity Amplitude Form}

Finally, we consider the decay $\frac{1}{2}^+\to\frac{3}{2}^++1^-$. A representative example is the vector-meson decay $\Omega_c^0\to\Omega^-\rho^+$~\cite{Zeng:2025}. Angular momentum conservation restricts the allowed helicity combinations through $\lvert\lambda\rvert=\lvert\lambda_B-\lambda_C\rvert\le1/2$, which leaves six independent helicity amplitudes $H_{\lambda_B,\lambda_C}$ distributed over the three vector-meson helicities $\lambda_C\in\{+1,0,-1\}$. The reduced density matrices $\rho_B$ and $\rho_C$, constructed in App.~\ref{app:dm}, are tridiagonal: coherence exists only between adjacent daughter helicity states ($\lvert\Delta\lambda_B\rvert=1$) originating from the same $\lambda_C$ sector, and all off-diagonal elements with $\lvert\Delta\lambda_B\rvert>1$ vanish identically.

The angular distribution is obtained by tracing over $\rho_{BC}$. By defining the sum
\begin{align}
\Sigma\equiv \lvert H_{+3/2,+1}\rvert^2+\lvert H_{+1/2,0}\rvert^2+\lvert H_{-1/2,-1}\rvert^2+\lvert H_{+1/2,+1}\rvert^2+\lvert H_{-1/2,0}\rvert^2+\lvert H_{-3/2,-1}\rvert^2\,,
\end{align}
one finds
\begin{equation}
\frac{d\Gamma}{d\cos\theta}\propto\mathrm{Tr}(\rho_{BC})=\frac12\,\Sigma\left(1+\alpha\,P_A\cos\theta\right),
\end{equation}
with the up-down asymmetry parameter for the parent baryon,
\begin{equation}\label{eq:alpha321}
\alpha=\frac{\lvert H_{+3/2,+1}\rvert^2+\lvert H_{+1/2,0}\rvert^2+\lvert H_{-1/2,-1}\rvert^2-\lvert H_{+1/2,+1}\rvert^2-\lvert H_{-1/2,0}\rvert^2-\lvert H_{-3/2,-1}\rvert^2}{\Sigma}\,.
\end{equation}

We emphasize that the polarization discussed below is the vector (rank-1) polarization of the spin-$3/2$ daughter baryon~\cite{Fano:1957,Doncel:1972}; the rank-2 (quadrupole) and rank-3 (octupole) multipoles that complete the description are collected in App.~\ref{app:quadrupole}. In the pseudoscalar channel of Sec.~\ref{sub:320}, only the central $2\times2$ block of $\rho_B$ is populated, so the vector polarization alone completely characterizes the daughter-baryon state. Here, in contrast, all four helicity states are populated, and the vector polarization captures only the rank-1 part of the full polarization; we focus on this component, which is directly relevant to analyses of the daughter baryon's subsequent decay.

The daughter-baryon polarization is $\vec{P}_B=\frac{2}{3}\,\mathrm{Tr}(\vec{S}\rho_B)/\mathrm{Tr}(\rho_B)$, evaluated with the full $4\times4$ spin-$3/2$ matrices. The longitudinal component takes the form
\begin{equation}
P_{Bz'}=\frac{2}{3}\frac{\mathrm{Tr}(S_z\rho_B)}{\mathrm{Tr}(\rho_B)}=\frac{\alpha_B+\eta\,P_A\cos\theta}{1+\alpha\,P_A\cos\theta}\,,
\end{equation}
where the two parameters $\alpha_B$ and $\eta$ are defined in full analogy with Sec.~\ref{sub:121},
\begin{align}
\alpha_B&=\frac{\lvert H_{+3/2,+1}\rvert^2+\frac13\lvert H_{+1/2,+1}\rvert^2+\frac13\lvert H_{+1/2,0}\rvert^2-\frac13\lvert H_{-1/2,0}\rvert^2-\frac13\lvert H_{-1/2,-1}\rvert^2-\lvert H_{-3/2,-1}\rvert^2}{\Sigma}\,,\label{eq:alphaB321}\\
\eta&=\frac{\lvert H_{+3/2,+1}\rvert^2-\frac13\lvert H_{+1/2,+1}\rvert^2+\frac13\lvert H_{+1/2,0}\rvert^2+\frac13\lvert H_{-1/2,0}\rvert^2-\frac13\lvert H_{-1/2,-1}\rvert^2+\lvert H_{-3/2,-1}\rvert^2}{\Sigma}\,.\label{eq:eta321}
\end{align}
Here, $\alpha_B$ measures the net longitudinal polarization of the spin-$3/2$ daughter $B$, while $\eta$ is the coefficient of the $P_A\cos\theta$ term in $P_{Bz'}$, i.e.\ the part of the longitudinal polarization transfer modulated by the emission angle. For the spin-$1/2$ daughter baryon of Sec.~\ref{sub:121}, $\eta$ equals the excess of the longitudinal ($\lambda_C=0$) over the transverse ($\lambda_C=\pm1$) states of the vector meson, since the two helicities $\lambda_B=\pm1/2$ carry equal $S_z$ weights. Here, in contrast, the highest-helicity amplitudes $H_{\pm3/2,\pm1}$ enter with $S_z$ eigenvalues $\pm3/2$, so that $\eta$ is no longer simply the longitudinal--transverse imbalance of $C$. As in Sec.~\ref{sub:121}, $P_{Bz'}$ retains the form $(\alpha_B+\eta P_A\cos\theta)/(1+\alpha P_A\cos\theta)$, so its derivative with respect to $\cos\theta$ is the constant $P_A(\eta-\alpha\alpha_B)/(1+\alpha P_A\cos\theta)^2$: the longitudinal polarization is monotonic, but with a direction set by the sign of $\eta-\alpha\alpha_B$ rather than fixed a priori. The transverse components are
\begin{equation}
P_{Bx'}=\frac{-\gamma_B\,P_A\sin\theta}{1+\alpha\,P_A\cos\theta}\,,\qquad
P_{By'}=\frac{\beta_B\,P_A\sin\theta}{1+\alpha\,P_A\cos\theta}\,,
\end{equation}
where the surviving in-plane and out-of-plane coherence parameters read
\begin{align}
\gamma_B=&\frac{\frac{2}{\sqrt3}\,\mathrm{Re}(H_{+3/2,+1}H_{+1/2,+1}^*)+\frac43\,\mathrm{Re}(H_{+1/2,0}H_{-1/2,0}^*)+\frac{2}{\sqrt3}\,\mathrm{Re}(H_{-1/2,-1}H_{-3/2,-1}^*)}{\Sigma}\,,\label{eq:gammaB321}\\
\beta_B=&\frac{\frac{2}{\sqrt3}\,\mathrm{Im}(H_{+3/2,+1}H_{+1/2,+1}^*)+\frac43\,\mathrm{Im}(H_{+1/2,0}H_{-1/2,0}^*)+\frac{2}{\sqrt3}\,\mathrm{Im}(H_{-1/2,-1}H_{-3/2,-1}^*)}{\Sigma}\,.\label{eq:betaB321}
\end{align}
The presence of six independent amplitudes in this case means that, as in the $\frac{1}{2}^+\to\frac{1}{2}^++1^-$ channel of Sec.~\ref{sub:121}, no unit-sphere-type constraint among the daughter baryon's polarization parameters holds.
We now complete the description by giving the polarization of the vector meson $C$. Its reduced density matrix $\rho_C=\mathrm{Tr}_B(\rho_{BC})$ is given in App.~\ref{app:dm}; the transverse ($\lambda_C=\pm1$) and longitudinal ($\lambda_C=0$) sectors overlap only through the intermediate daughter helicities $\lambda_B=\pm1/2$, so the highest-helicity amplitudes $H_{\pm3/2,\pm1}$ contribute only to the diagonal (longitudinal) polarization. The vector-meson polarization $\vec{P}_C=\mathrm{Tr}(\vec{S}_C\rho_C)/\mathrm{Tr}(\rho_C)$, with the same spin-$1$ operators $\vec{S}_C$ as in Sec.~\ref{sub:121}, then has the longitudinal component
\begin{equation}
P_{Cz'}=\frac{\alpha_C+\eta_C\,P_A\cos\theta}{1+\alpha\,P_A\cos\theta}\,,\label{eq:PCz321}
\end{equation}
with
\begin{align}
\alpha_C&=\frac{\lvert H_{+3/2,+1}\rvert^2+\lvert H_{+1/2,+1}\rvert^2-\lvert H_{-1/2,-1}\rvert^2-\lvert H_{-3/2,-1}\rvert^2}{\Sigma}\,,\label{eq:alphaC321}\\
\eta_C&=\frac{\lvert H_{+3/2,+1}\rvert^2-\lvert H_{+1/2,+1}\rvert^2-\lvert H_{-1/2,-1}\rvert^2+\lvert H_{-3/2,-1}\rvert^2}{\Sigma}\,,\label{eq:etaC321}
\end{align}
and the two transverse components
\begin{align}
P_{Cx'}
&=\frac{-\gamma_C\,P_A\sin\theta}{1+\alpha\,P_A\cos\theta}\,,\notag\\
P_{Cy'}
&=\frac{\beta_C\,P_A\sin\theta}{1+\alpha\,P_A\cos\theta}\,,
\end{align}
with
\begin{align}
\gamma_C&=\frac{\sqrt{2}\,\mathrm{Re}\bigl(H_{+1/2,+1}H_{+1/2,0}^*+H_{-1/2,0}H_{-1/2,-1}^*\bigr)}{\Sigma}\,,\label{eq:gammaC321}\\
\beta_C&=\frac{\sqrt{2}\,\mathrm{Im}\bigl(H_{+1/2,+1}H_{+1/2,0}^*+H_{-1/2,0}H_{-1/2,-1}^*\bigr)}{\Sigma}\,.\label{eq:betaC321}
\end{align}
Thus, for both vector-meson channels, the known parent polarization determines not only the daughter-baryon polarization but also the full vector polarization of the meson, through transfer coefficients constructed from the same set of helicity amplitudes.

\subsubsection{Partial-wave Form}

As in Sec.~\ref{sub:121}, a general weak amplitude for this process can be written in terms of on-shell covariant structures~\citep{Cheng:1996cs},
\begin{equation}\label{eq:amp321}
\mathcal{A} = \epsilon_\mu^{*}(p_C,\lambda_C)\bar{u}_\nu(p_B,\lambda_B)\Big[g^{\nu\mu}(C_1 + D_1\gamma_5)
+ p_{A}^\nu\gamma^\mu(C_2 + D_2\gamma_5) + p_{A}^\nu p_{B}^\mu(C_3 + D_3\gamma_5)\Big]u(p_A,\lambda_A)\,,
\end{equation}
where $C_i$ and $D_i$ ($i=1,2,3$) are, respectively, the parity-conserving and parity-violating form factors, and $u_\nu(p_B,\lambda_B)$ is the Rarita--Schwinger vector spinor of Eq.~\eqref{eq:rsspinor}. To extract the six reduced helicity amplitudes we work, as in Sec.~\ref{sub:320}, in the rest frame of $A$ with $B$ emitted along the $+z$ axis and $C$ recoiling along $-z$. The vector-meson polarization vectors $\epsilon^\mu(p_C,\lambda_C)$ are those of Eq.~\eqref{eq:epspol}. The vector spinor, in turn, is built from the daughter-baryon polarization vectors $\epsilon^\mu(p_B,\lambda_V)$, which for a particle moving along $+z$ read
\begin{equation}
\epsilon^\mu(p_B,0)=\frac{1}{m_B}\,(\lvert\vec p\rvert,\,0,\,0,\,E_B)\,,\qquad
\epsilon^\mu(p_B,\pm1)=\frac{1}{\sqrt{2}}\,(0,\,\mp1,\,-i,\,0)\,.
\end{equation}
The transverse components of $\epsilon^\mu(p_B,\pm1)$ carry the opposite sign of those of $\epsilon^\mu(p_C,\pm1)$ in Eq.~\eqref{eq:epspol}, reflecting that $C$ recoils along $-z$: its helicity $\lambda_C$ is measured along its own direction of motion. Substituting these together with the two-component spinors of Eq.~\eqref{eq:spinors}, and using $\lambda\equiv\lambda_B-\lambda_C$ as the helicity-difference index (with $\lambda_A$ connected to it by the Wigner $d$-function), yields the six independent reduced helicity amplitudes
\begin{align}
H_{+3/2,+1}&=C_1\sqrt{Q_+}-D_1\sqrt{Q_-}\,, &
H_{-3/2,-1}&=C_1\sqrt{Q_+}+D_1\sqrt{Q_-}\,,\label{eq:H321a}\\
H_{+1/2,+1}&=\frac{1}{\sqrt3}\Big(\widetilde C\,\sqrt{Q_+}+\widetilde D\,\sqrt{Q_-}\Big)\,, &
H_{-1/2,-1}&=\frac{1}{\sqrt3}\Big(\widetilde C\,\sqrt{Q_+}-\widetilde D\,\sqrt{Q_-}\Big)\,,\label{eq:H321b}\\
H_{+1/2,0}&=\frac{\sqrt{Q_+}\,T_C-\sqrt{Q_-}\,T_D}{\sqrt6\,m_B m_C}\,, &
H_{-1/2,0}&=\frac{\sqrt{Q_+}\,T_C+\sqrt{Q_-}\,T_D}{\sqrt6\,m_B m_C}\,,\label{eq:H321c}
\end{align}
in terms of the four shorthand combinations
\begin{equation}\label{eq:tildef}
\begin{aligned}
\widetilde C&\equiv C_1-\frac{Q_-}{m_B}C_2\,,\\
\widetilde D&\equiv D_1-\frac{Q_+}{m_B}D_2\,,\\
T_C&\equiv (M_+M_--m_C^2)\,C_1+Q_-M_+\,C_2+\frac{Q_+Q_-}{2}\,C_3\,,\\
T_D&\equiv (M_+M_--m_C^2)\,D_1-Q_+M_-\,D_2+\frac{Q_+Q_-}{2}\,D_3\,.
\end{aligned}
\end{equation}

The sum of squared moduli that normalizes all observables reduces to
\begin{equation}\label{eq:Sigma321}
\Sigma = 2\Big(Q_+\lvert C_1\rvert^2+Q_-\lvert D_1\rvert^2\Big)
+\frac{2}{3}\Big(Q_+\lvert\widetilde C\rvert^2+Q_-\lvert\widetilde D\rvert^2\Big)
+\frac{1}{3m_B^2m_C^2}\Big(Q_+\lvert T_C\rvert^2+Q_-\lvert T_D\rvert^2\Big)\,,
\end{equation}
which coincides with the spin- and polarization-summed matrix element of Ref.~\cite{Zeng:2025} up to the phase-space and spin-average factors. Substituting Eqs.~\eqref{eq:H321a}--\eqref{eq:H321c} into Eqs.~\eqref{eq:alpha321}, \eqref{eq:alphaB321}, \eqref{eq:eta321}, \eqref{eq:gammaB321}, and \eqref{eq:betaB321}, the five observables take the explicit form-factor form
\begin{align}
\alpha   &= -\frac{4\sqrt{Q_+Q_-}}{\Sigma}\Big[\mathrm{Re}(C_1D_1^*)+\tfrac13\,\mathrm{Re}(\widetilde C\widetilde D^*)+\frac{1}{6m_B^2m_C^2}\mathrm{Re}(T_CT_D^*)\Big]\,,\label{eq:alpha321ff}\\
\eta     &= \frac{1}{\Sigma}\Big[2\bigl(Q_+\lvert C_1\rvert^2+Q_-\lvert D_1\rvert^2\bigr)-\tfrac29\bigl(Q_+\lvert\widetilde C\rvert^2+Q_-\lvert\widetilde D\rvert^2\bigr)+\frac{1}{9m_B^2m_C^2}\bigl(Q_+\lvert T_C\rvert^2+Q_-\lvert T_D\rvert^2\bigr)\Big]\,,\\
\alpha_B &= \frac{\sqrt{Q_+Q_-}}{\Sigma}\Big[-4\,\mathrm{Re}(C_1D_1^*)+\tfrac49\,\mathrm{Re}(\widetilde C\widetilde D^*)-\frac{2}{9m_B^2m_C^2}\mathrm{Re}(T_CT_D^*)\Big]\,,\\
\gamma_B &= \frac{1}{\Sigma}\Big[\tfrac43\Big(Q_+\,\mathrm{Re}(C_1\widetilde C^*)-Q_-\,\mathrm{Re}(D_1\widetilde D^*)\Big)+\frac{2}{9m_B^2m_C^2}\Big(Q_+\lvert T_C\rvert^2-Q_-\lvert T_D\rvert^2\Big)\Big]\,,\\
\beta_B  &= \frac{4\sqrt{Q_+Q_-}}{3\Sigma}\Big[\mathrm{Im}(C_1\widetilde D^*-D_1\widetilde C^*)+\frac{1}{3m_B^2m_C^2}\mathrm{Im}(T_CT_D^*)\Big]\,.\label{eq:beta321ff}
\end{align}
Here $\alpha$, $\alpha_B$, and $\beta_B$ are pure parity-violating interference observables, proportional to $C_iD_j^*$, while $\eta$ and $\gamma_B$ receive both parity-conserving ($C_i$) and parity-violating ($D_i$) contributions. A common overall phase of all form factors is unobservable.
Likewise, the four vector-meson polarization parameters of Eqs.~\eqref{eq:alphaC321}, \eqref{eq:etaC321}, \eqref{eq:gammaC321}, and \eqref{eq:betaC321} take the explicit form-factor form
\begin{align}
\alpha_C &= \frac{4\sqrt{Q_+Q_-}}{\Sigma}\Big[-\mathrm{Re}(C_1D_1^*)+\tfrac13\,\mathrm{Re}(\widetilde C\widetilde D^*)\Big]\,,\label{eq:alphaC321ff}\\
\eta_C   &= \frac{1}{\Sigma}\Big[2\bigl(Q_+\lvert C_1\rvert^2+Q_-\lvert D_1\rvert^2\bigr)-\tfrac23\bigl(Q_+\lvert\widetilde C\rvert^2+Q_-\lvert\widetilde D\rvert^2\bigr)\Big]\,,\label{eq:etaC321ff}\\
\gamma_C &= \frac{2}{3m_Bm_C\,\Sigma}\Big[Q_+\,\mathrm{Re}\bigl(\widetilde C T_C^*\bigr)-Q_-\,\mathrm{Re}\bigl(\widetilde D T_D^*\bigr)\Big]\,,\label{eq:gammaC321ff}\\
\beta_C  &= \frac{2\sqrt{Q_+Q_-}}{3m_Bm_C\,\Sigma}\Big[\mathrm{Im}\bigl(\widetilde D T_C^*\bigr)-\mathrm{Im}\bigl(\widetilde C T_D^*\bigr)\Big]\,.\label{eq:betaC321ff}
\end{align}
Similarly, $\alpha_C$ and $\beta_C$ are pure parity-violating interference observables, while $\eta_C$ and $\gamma_C$ receive both parity-conserving and parity-violating contributions.

\section{Conclusion}
\label{sec:con}

Using the Jacob--Wick helicity formalism and spin-density matrices, we have derived the final-state polarization induced by a polarized spin-$1/2$ parent baryon, treated as a known input, in the four two-body decay classes $\frac12^+\to\frac12^++0^-$, $\frac12^+\to\frac12^++1^-$, $\frac12^+\to\frac32^++0^-$, and $\frac12^+\to\frac32^++1^-$. For the spin-$1/2$ pseudoscalar mode the daughter-baryon polarization reproduces the standard Lee--Yang result encoded in $\alpha$, $\beta$, $\gamma$; the other three channels are described by the corresponding generalized transfer parameters, which we express in terms of the helicity amplitudes. In the two vector-meson channels we have in addition given the meson polarization vector, so the full final-state polarization is specified.

Two general conclusions follow. First, the unit-sphere identity $\alpha^2+\beta^2+\gamma^2=1$ is a direct consequence of having only two independent helicity amplitudes: it holds in both pseudoscalar modes, where for the spin-$3/2$ daughter baryon the physical polarization carries an extra factor $1/s=2/3$, but is not in general satisfied by the vector-meson modes, whose richer helicity structure admits more independent parameters. Second, for the spin-$3/2$ daughter baryon the vector polarization captures only the rank-1 part of the spin state, so we have also provided the rank-2 (quadrupole) and rank-3 (octupole) multipoles in App.~\ref{app:quadrupole}. Evaluating the helicity amplitudes through partial-wave form-factor parametrizations of the decay vertices connects the observables to the underlying $S$- and $P$-wave couplings, denoted by $A,B$ ($A_i,B_i$) for a spin-$1/2$ and by $C,D$ ($C_i,D_i$) for a spin-$3/2$ daughter baryon in the pseudoscalar and vector-meson modes, respectively.

Throughout we have used a single set of helicity, spin-density-matrix, and polarization-axis conventions, so that the predicted polarization, including the signs of the transverse components fixed by the right-handed helicity frame and the definition of $\beta$, is unambiguously specified; this should facilitate consistent comparison with experiment and support both the prediction of the final-state polarization and the extraction of parent polarizations from measured angular distributions.

\section*{Acknowledgements}

This work is supported by NSFC under Grant Nos.~12475095 and~U1932104.

\appendix

\section{Spin-density-matrix construction}
\label{app:dm}

In this appendix we collect the explicit construction of the reduced density matrices $\rho_B$ and $\rho_C$ and of the two-component spinors used in Sec.~\ref{sec:LY}. Throughout, the parent density matrix $\rho_A$ of Eq.~\eqref{eq:rhoA} is understood.

\subsection{Two-component spinors}
\label{app:spinors}

In the rest frame of $A$ with $B$ emitted along the $+z$ axis, the Dirac spinors have the standard two-component form
\begin{equation}\label{eq:spinors}
u(p_A,\lambda)=\begin{pmatrix}\sqrt{2m_A}\,\chi_\lambda\\0\end{pmatrix},\qquad
u(p_B,\lambda)=\begin{pmatrix}\sqrt{E_B+m_B}\,\chi_\lambda\\2\lambda\sqrt{E_B-m_B}\,\chi_\lambda\end{pmatrix},
\end{equation}
with $\chi_\lambda$ the two-component Pauli spinor of helicity $\lambda=\pm1/2$, i.e.\ the eigenstate of $\sigma_z$ with eigenvalue $2\lambda$,
\begin{equation}
\chi_{+1/2}=\begin{pmatrix}1\\0\end{pmatrix},\qquad
\chi_{-1/2}=\begin{pmatrix}0\\1\end{pmatrix},
\end{equation}
and $E_B=(m_A^2+m_B^2-m_C^2)/(2m_A)$ the energy of $B$ in the rest frame of $A$.

\subsection{$A(\frac{1}{2}^+)\to B(\frac{1}{2}^+)+C(0^-)$}
\label{app:dm120}

According to Eq.~\eqref{eq:amplitudeM}, the transition amplitude reads
\begin{equation}\label{eq:amplitude}
\mathcal{M}=d^{1/2}_{\lambda_A,\lambda_B}(\theta)\,H_{\lambda_B,\lambda_C}\,,
\end{equation}
with $\lambda_C=0$ and $\lambda=\lambda_B=\pm 1/2$. The $d$-matrix in this case is
\begin{equation}
d^{1/2}_{\lambda_A,\lambda_B}(\theta)=
\begin{pmatrix}
d^{1/2}_{1/2,1/2} & d^{1/2}_{1/2,-1/2}\\[2pt]
d^{1/2}_{-1/2,1/2} & d^{1/2}_{-1/2,-1/2}
\end{pmatrix}
=
\begin{pmatrix}
\cos\frac{\theta}{2} & -\sin\frac{\theta}{2}\\[2pt]
\sin\frac{\theta}{2} & \cos\frac{\theta}{2}
\end{pmatrix}.
\end{equation}
The transition amplitude $\mathcal{M}$ is then a $2\times2$ matrix mapping the parent spin basis $(\lambda_A=+1/2,-1/2)$ to the daughter helicity basis $(\lambda_B=+1/2,-1/2)$,
\begin{equation}\label{eq:amp12120}
\mathcal{M}=
\begin{pmatrix}
H_{+1/2,0}\cos\frac{\theta}{2} & H_{+1/2,0}\sin\frac{\theta}{2}\\[4pt]
-H_{-1/2,0}\sin\frac{\theta}{2} & H_{-1/2,0}\cos\frac{\theta}{2}
\end{pmatrix}.
\end{equation}
Since $C$ is a pseudoscalar, $\rho_{BC}=\rho_B$. Substituting Eqs.~\eqref{eq:amp12120} and~\eqref{eq:rhoA} into Eq.~\eqref{eq:rhoB} gives
\begin{equation}
\rho_B=
\frac12\begin{pmatrix}
\lvert H_{+1/2,0}\rvert^2(1+P_A\cos\theta) & -\,H_{+1/2,0}H_{-1/2,0}^*\,P_A\sin\theta\\[4pt]
-\,H_{+1/2,0}^*H_{-1/2,0}\,P_A\sin\theta & \lvert H_{-1/2,0}\rvert^2(1-P_A\cos\theta)
\end{pmatrix}.
\end{equation}

\subsection{$A(\frac{1}{2}^+)\to B(\frac{1}{2}^+)+C(1^-)$}
\label{app:dm121}

Writing the transition amplitude as three $2\times2$ matrices, one for each value of the vector-meson helicity $\lambda_C\in\{+1,0,-1\}$, the daughter-baryon density matrix $\rho_B=\mathrm{Tr}_C(\rho_{BC})$ is the incoherent sum
\begin{equation}
(\rho_B)_{\lambda_B,\lambda'_B}=\sum_{\lambda_C}\sum_{\lambda_A,\lambda'_A}\mathcal{M}^{(\lambda_C)}_{\lambda_B,\lambda_A}\,(\rho_A)_{\lambda_A,\lambda'_A}\,\mathcal{M}^{(\lambda_C)*}_{\lambda'_B,\lambda'_A}\,,
\end{equation}
where the matrix elements follow from the Jacob--Wick expansion,
\begin{equation}
\mathcal{M}^{(\lambda_C)}_{\lambda_B,\lambda_A}=H_{\lambda_B,\lambda_C}\,d^{1/2}_{\lambda_A,\lambda_B-\lambda_C}(\theta)\,,
\end{equation}
with the $d$-functions $\cos\frac{\theta}{2}$ and $\pm\sin\frac{\theta}{2}$ as in App.~\ref{app:dm120}. The three sub-matrices then read
\begin{align}
\mathcal{M}^{(+1)}&=
\begin{pmatrix}
-H_{+1/2,+1}\sin\frac{\theta}{2} & H_{+1/2,+1}\cos\frac{\theta}{2}\\[4pt]
0 & 0
\end{pmatrix},\\
\mathcal{M}^{(0)}&=
\begin{pmatrix}
H_{+1/2,0}\cos\frac{\theta}{2} & H_{+1/2,0}\sin\frac{\theta}{2}\\[4pt]
-H_{-1/2,0}\sin\frac{\theta}{2} & H_{-1/2,0}\cos\frac{\theta}{2}
\end{pmatrix},\\
\mathcal{M}^{(-1)}&=
\begin{pmatrix}
0 & 0\\[4pt]
H_{-1/2,-1}\cos\frac{\theta}{2} & H_{-1/2,-1}\sin\frac{\theta}{2}
\end{pmatrix}.
\end{align}
The constraint $|\lambda_B-\lambda_C|\leq1/2$ restricts $\lambda_B$ to $+1/2$, $\{+1/2,-1/2\}$, and $-1/2$ for $\lambda_C=+1$, $0$, and $-1$, respectively; it constrains $\lambda=\lambda_B-\lambda_C$, not the parent projection $\lambda_A$, which is connected to $\lambda$ by the Wigner $d$-function.

With the parent density matrix of Eq.~\eqref{eq:rhoA}, the contributions to $\rho_B$ from each $\lambda_C$ sector are
\begin{align}
\mathcal{M}^{(+1)}\rho_A \mathcal{M}^{(+1)\dagger}&=\frac12
\begin{pmatrix}
\lvert H_{+1/2,+1}\rvert^2(1-P_A\cos\theta) & 0\\[4pt]
0 & 0
\end{pmatrix},\\
\mathcal{M}^{(-1)}\rho_A \mathcal{M}^{(-1)\dagger}&=\frac12
\begin{pmatrix}
0 & 0\\[4pt]
0 & \lvert H_{-1/2,-1}\rvert^2(1+P_A\cos\theta)
\end{pmatrix},\\
\mathcal{M}^{(0)}\rho_A \mathcal{M}^{(0)\dagger}&=\frac12
\begin{pmatrix}
\lvert H_{+1/2,0}\rvert^2(1+P_A\cos\theta) & -H_{+1/2,0}H_{-1/2,0}^*\,P_A\sin\theta\\[4pt]
-H_{+1/2,0}^*H_{-1/2,0}\,P_A\sin\theta & \lvert H_{-1/2,0}\rvert^2(1-P_A\cos\theta)
\end{pmatrix}.
\end{align}
Summing the three contributions, the full daughter density matrix is
\begin{equation}
\rho_B=\begin{pmatrix}(\rho_B)_{++}&(\rho_B)_{+-}\\[2pt](\rho_B)_{-+}&(\rho_B)_{--}\end{pmatrix},
\end{equation}
whose matrix elements are
\begin{align}
(\rho_B)_{++}&=\frac12\Big[\lvert H_{+1/2,0}\rvert^2(1+P_A\cos\theta)+\lvert H_{+1/2,+1}\rvert^2(1-P_A\cos\theta)\Big]\,,\\
(\rho_B)_{--}&=\frac12\Big[\lvert H_{-1/2,0}\rvert^2(1-P_A\cos\theta)+\lvert H_{-1/2,-1}\rvert^2(1+P_A\cos\theta)\Big]\,,\\
(\rho_B)_{+-}&=-\frac12\,H_{+1/2,0}H_{-1/2,0}^*\,P_A\sin\theta\,,\\
(\rho_B)_{-+}&=-\frac12\,H_{+1/2,0}^*H_{-1/2,0}\,P_A\sin\theta\,.
\end{align}
The diagonal entries receive contributions from all three sectors, the transverse states ($\lambda_C=\pm1$) entering only through these diagonal elements. The off-diagonal entries, by contrast, receive contributions only from the longitudinal ($\lambda_C=0$) sector, and satisfy $(\rho_B)_{-+}=(\rho_B)_{+-}^*$, as required by hermiticity.

Tracing $\rho_{BC}$ instead over the daughter helicities $\lambda_B$ gives the vector-meson density matrix, in the helicity basis $\{\lvert+1\rangle,\lvert 0\rangle,\lvert-1\rangle\}$,
\begin{equation}
\rho_C=\begin{pmatrix}(\rho_C)_{++}&(\rho_C)_{+0}&0\\[2pt](\rho_C)_{0+}&(\rho_C)_{00}&(\rho_C)_{0-}\\[2pt]0&(\rho_C)_{-0}&(\rho_C)_{--}\end{pmatrix},
\end{equation}
with the matrix elements
\begin{align}
(\rho_C)_{++}&=\frac12\,\lvert H_{+1/2,+1}\rvert^2(1-P_A\cos\theta)\,,\\
(\rho_C)_{00}&=\frac12\Big[\lvert H_{+1/2,0}\rvert^2(1+P_A\cos\theta)+\lvert H_{-1/2,0}\rvert^2(1-P_A\cos\theta)\Big]\,,\\
(\rho_C)_{--}&=\frac12\,\lvert H_{-1/2,-1}\rvert^2(1+P_A\cos\theta)\,,\\
(\rho_C)_{+0}&=-\frac12\,H_{+1/2,+1}H_{+1/2,0}^*\,P_A\sin\theta\,,\\
(\rho_C)_{-0}&=-\frac12\,H_{-1/2,-1}H_{-1/2,0}^*\,P_A\sin\theta\,,
\end{align}
the lower-triangle entries following from hermiticity, $(\rho_C)_{0+}=(\rho_C)_{+0}^*$ and $(\rho_C)_{0-}=(\rho_C)_{-0}^*$. The transverse ($\lambda_C=\pm1$) sectors each overlap with only one daughter helicity, whereas the longitudinal ($\lambda_C=0$) sector overlaps with both, so that the off-diagonal elements of $\rho_C$ receive contributions from the coherences $H_{+1/2,+1}H_{+1/2,0}^*$ and $H_{-1/2,0}H_{-1/2,-1}^*$, while the element connecting $\lambda_C=+1$ and $\lambda_C=-1$ vanishes identically.

\subsection{$A(\frac{1}{2}^+)\to B(\frac{3}{2}^+)+C(0^-)$}
\label{app:dm320}

The transition amplitude reads
\begin{equation}
\mathcal{M}=d^{1/2}_{\lambda_A,\lambda_B}(\theta)\,H_{\lambda_B,0}\,.
\end{equation}
Since $J_A=1/2$ and $\lambda_C=0$, the constraint $|\lambda_B|=|\lambda_B-\lambda_C|\leq1/2$ forbids the $\lambda_B=\pm3/2$ states, leaving only $\lambda_B=\pm1/2$; the parent projection $\lambda_A=\pm1/2$ is not fixed to equal $\lambda_B$ at a general emission angle. The transition matrix mapping the parent spin states $(\lambda_A=+1/2,-1/2)$ to the daughter helicities $(\lambda_B=+3/2,+1/2,-1/2,-3/2)$ is then
\begin{equation}
\mathcal{M}=
\begin{pmatrix}
0 & 0\\[2pt]
H_{+1/2,0}\cos\frac{\theta}{2} & H_{+1/2,0}\sin\frac{\theta}{2}\\[2pt]
-H_{-1/2,0}\sin\frac{\theta}{2} & H_{-1/2,0}\cos\frac{\theta}{2}\\[2pt]
0 & 0
\end{pmatrix},
\end{equation}
so that the $4\times4$ spin-density matrix $\rho_B=\mathcal{M}\rho_A \mathcal{M}^\dagger$ is
\begin{equation}
\rho_B=
\begin{pmatrix}
0 & 0 & 0 & 0\\[2pt]
0 & \frac12\lvert H_{+1/2,0}\rvert^2(1+P_A\cos\theta) & -\frac12\,H_{+1/2,0}H_{-1/2,0}^*\,P_A\sin\theta & 0\\[2pt]
0 & -\frac12\,H_{+1/2,0}^*H_{-1/2,0}\,P_A\sin\theta & \frac12\lvert H_{-1/2,0}\rvert^2(1-P_A\cos\theta) & 0\\[2pt]
0 & 0 & 0 & 0
\end{pmatrix}.
\end{equation}

For the partial-wave evaluation, the Rarita--Schwinger vector spinor for a spin-$3/2$ particle is constructed by coupling the spin-$1$ polarization vector and the spin-$1/2$ Dirac spinor to total spin $3/2$,
\begin{equation}\label{eq:rsspinor}
u_\mu(p_B,\lambda_B)=\sum_{\lambda'_V,\lambda'_B}\langle 1,\lambda'_V;1/2,\lambda'_B\vert3/2,\lambda_B\rangle\,\epsilon_\mu(p_B,\lambda'_V)\,u(p_B,\lambda'_B)\,,
\end{equation}
where the bracket $\langle 1,\lambda'_V;1/2,\lambda'_B\vert3/2,\lambda_B\rangle$ denotes the standard Clebsch--Gordan coefficient in the Condon--Shortley phase convention~\cite{Varshalovich:1988}, and the vector spinor satisfies $p_B^\mu u_\mu(p_B,\lambda_B)=0$, so that in the parent rest frame $p_C^\mu u_\mu(p_B,\lambda_B)=p_A^\mu u_\mu(p_B,\lambda_B)=m_Au_0(p_B,\lambda_B)$. For a vector spinor moving along the $+z$ axis, only the longitudinal polarization vector
\begin{equation}
\epsilon^\mu(p_B,0)=\left(\frac{\lvert\vec{p}_B\rvert}{m_B},0,0,\frac{E_B}{m_B}\right)
\end{equation}
has a nonzero time component, and $\langle1,0;1/2,\pm1/2\vert3/2,\pm1/2\rangle=\sqrt{2/3}$, so that
\begin{equation}
u_0(p_B,\pm1/2)=\sqrt{\frac23}\,\frac{\lvert\vec{p}_B\rvert}{m_B}\,u(p_B,\pm1/2)\,.
\end{equation}
The spinor matrix elements are
\begin{align}
\bar{u}(p_B,\pm1/2)u(p_A,\pm1/2)&=\sqrt{Q_+}\,,\\
\bar{u}(p_B,\pm1/2)\gamma_5u(p_A,\pm1/2)&=\mp\sqrt{Q_-}\,.
\end{align}

\subsection{$A(\frac{1}{2}^+)\to B(\frac{3}{2}^+)+C(1^-)$}
\label{app:dm321}

The transition sub-matrices $\mathcal{M}^{(\lambda_C)}$ are constructed as in App.~\ref{app:dm121}, with the parent helicities $\lambda_A\in\{+1/2,-1/2\}$ mapped to the daughter helicities $\lambda_B\in\{+3/2,+1/2,-1/2,-3/2\}$. For $\lambda_C=+1$ (with $\lambda_B\in\{+3/2,+1/2\}$),
\begin{equation}
\mathcal{M}^{(+1)}=
\begin{pmatrix}
H_{+3/2,+1}\cos\frac{\theta}{2} & H_{+3/2,+1}\sin\frac{\theta}{2}\\[2pt]
-H_{+1/2,+1}\sin\frac{\theta}{2} & H_{+1/2,+1}\cos\frac{\theta}{2}\\[2pt]
0 & 0\\[2pt]
0 & 0
\end{pmatrix}\,;
\end{equation}
for $\lambda_C=0$ (with $\lambda_B\in\{+1/2,-1/2\}$),
\begin{equation}
\mathcal{M}^{(0)}=
\begin{pmatrix}
0 & 0\\[2pt]
H_{+1/2,0}\cos\frac{\theta}{2} & H_{+1/2,0}\sin\frac{\theta}{2}\\[2pt]
-H_{-1/2,0}\sin\frac{\theta}{2} & H_{-1/2,0}\cos\frac{\theta}{2}\\[2pt]
0 & 0
\end{pmatrix}\,;
\end{equation}
and for $\lambda_C=-1$ (with $\lambda_B\in\{-1/2,-3/2\}$),
\begin{equation}
\mathcal{M}^{(-1)}=
\begin{pmatrix}
0 & 0\\[2pt]
0 & 0\\[2pt]
H_{-1/2,-1}\cos\frac{\theta}{2} & H_{-1/2,-1}\sin\frac{\theta}{2}\\[2pt]
-H_{-3/2,-1}\sin\frac{\theta}{2} & H_{-3/2,-1}\cos\frac{\theta}{2}
\end{pmatrix}\,.
\end{equation}
The incoherent sum $\rho_B=\sum_{\lambda_C}\mathcal{M}^{(\lambda_C)}\rho_A \mathcal{M}^{(\lambda_C)\dagger}$ yields the $4\times4$ daughter density matrix
\begin{equation}
\rho_B=
\begin{pmatrix}
(\rho_B)_{3/2,3/2} & (\rho_B)_{3/2,1/2} & 0 & 0\\[2pt]
(\rho_B)_{1/2,3/2} & (\rho_B)_{1/2,1/2} & (\rho_B)_{1/2,-1/2} & 0\\[2pt]
0 & (\rho_B)_{-1/2,1/2} & (\rho_B)_{-1/2,-1/2} & (\rho_B)_{-1/2,-3/2}\\[2pt]
0 & 0 & (\rho_B)_{-3/2,-1/2} & (\rho_B)_{-3/2,-3/2}
\end{pmatrix}\,,
\end{equation}
whose elements are
\begin{align}
(\rho_B)_{3/2,3/2}&=\frac12\lvert H_{+3/2,+1}\rvert^2(1+P_A\cos\theta)\,,\\
(\rho_B)_{1/2,1/2}&=\frac12\Big[\lvert H_{+1/2,0}\rvert^2(1+P_A\cos\theta)+\lvert H_{+1/2,+1}\rvert^2(1-P_A\cos\theta)\Big]\,,\\
(\rho_B)_{-1/2,-1/2}&=\frac12\Big[\lvert H_{-1/2,0}\rvert^2(1-P_A\cos\theta)+\lvert H_{-1/2,-1}\rvert^2(1+P_A\cos\theta)\Big]\,,\\
(\rho_B)_{-3/2,-3/2}&=\frac12\lvert H_{-3/2,-1}\rvert^2(1-P_A\cos\theta)\,,\\
(\rho_B)_{3/2,1/2}&=-\frac12\,H_{+3/2,+1}H_{+1/2,+1}^*\,P_A\sin\theta\,,\\
(\rho_B)_{1/2,-1/2}&=-\frac12\,H_{+1/2,0}H_{-1/2,0}^*\,P_A\sin\theta\,,\\
(\rho_B)_{-1/2,-3/2}&=-\frac12\,H_{-1/2,-1}H_{-3/2,-1}^*\,P_A\sin\theta\,,
\end{align}
with the lower-triangle entries fixed by hermiticity.

Tracing $\rho_{BC}$ instead over the four daughter helicities $\lambda_B\in\{\pm3/2,\pm1/2\}$ gives the vector-meson density matrix, in the helicity basis $\{\lvert+1\rangle,\lvert 0\rangle,\lvert-1\rangle\}$,
\begin{equation}
\rho_C=\begin{pmatrix}(\rho_C)_{++}&(\rho_C)_{+0}&0\\[2pt](\rho_C)_{0+}&(\rho_C)_{00}&(\rho_C)_{0-}\\[2pt]0&(\rho_C)_{-0}&(\rho_C)_{--}\end{pmatrix},
\end{equation}
with the matrix elements
\begin{align}
(\rho_C)_{++}&=\frac12\Big[\lvert H_{+3/2,+1}\rvert^2(1+P_A\cos\theta)+\lvert H_{+1/2,+1}\rvert^2(1-P_A\cos\theta)\Big]\,,\\
(\rho_C)_{00}&=\frac12\Big[\lvert H_{+1/2,0}\rvert^2(1+P_A\cos\theta)+\lvert H_{-1/2,0}\rvert^2(1-P_A\cos\theta)\Big]\,,\\
(\rho_C)_{--}&=\frac12\Big[\lvert H_{-1/2,-1}\rvert^2(1+P_A\cos\theta)+\lvert H_{-3/2,-1}\rvert^2(1-P_A\cos\theta)\Big]\,,\\
(\rho_C)_{+0}&=-\frac12\,H_{+1/2,+1}H_{+1/2,0}^*\,P_A\sin\theta\,,\\
(\rho_C)_{-0}&=-\frac12\,H_{-1/2,-1}H_{-1/2,0}^*\,P_A\sin\theta\,,
\end{align}
with $(\rho_C)_{0+}=(\rho_C)_{+0}^*$ and $(\rho_C)_{0-}=(\rho_C)_{-0}^*$.

\section{Reduction of spin-$3/2$ operators in the $\pm1/2$ subspace}
\label{app:subspace}

In this appendix we justify the reduction of the spin-$3/2$ operators used in Secs.~\ref{sub:320} and~\ref{sub:321}. A particle of spin $s$ possesses a $(2s+1)$-dimensional spin space, so that a spin-$1/2$ particle is described by $2\times2$ matrices (the Pauli matrices) while a spin-$3/2$ particle requires $4\times4$ matrices. These matrices represent the angular-momentum operators $S_x$, $S_y$, and $S_z$, which satisfy the standard commutation relations (in natural units, $\hbar=1$)
\begin{equation}
[S_i,S_j]=i\,\epsilon_{ijk}\,S_k\,.
\end{equation}
For spin $3/2$ the standard basis is $\lvert 3/2,+3/2\rangle$, $\lvert 3/2,+1/2\rangle$, $\lvert 3/2,-1/2\rangle$, and $\lvert 3/2,-3/2\rangle$, in which $S_z$ is diagonal,
\begin{equation}
S_z=\frac12\,\mathrm{diag}(3,1,-1,-3)\,.
\end{equation}
The raising and lowering operators $S_\pm\equiv S_x\pm iS_y$ act on a state $\lvert s,m\rangle$ as
\begin{equation}
S_\pm\lvert s,m\rangle=\sqrt{s(s+1)-m(m\pm1)}\,\lvert s,m\pm1\rangle\,,
\end{equation}
which for $s=3/2$ yields
\begin{equation}
S_+=
\begin{pmatrix}
0 & \sqrt{3} & 0 & 0\\
0 & 0 & 2 & 0\\
0 & 0 & 0 & \sqrt{3}\\
0 & 0 & 0 & 0
\end{pmatrix},
\qquad
S_-=
\begin{pmatrix}
0 & 0 & 0 & 0\\
\sqrt{3} & 0 & 0 & 0\\
0 & 2 & 0 & 0\\
0 & 0 & \sqrt{3} & 0
\end{pmatrix}.
\end{equation}
The Cartesian components then follow from $S_x=\tfrac12(S_++S_-)$ and $S_y=\tfrac{1}{2i}(S_+-S_-)$,
\begin{equation}
S_x=\frac12
\begin{pmatrix}
0 & \sqrt{3} & 0 & 0\\
\sqrt{3} & 0 & 2 & 0\\
0 & 2 & 0 & \sqrt{3}\\
0 & 0 & \sqrt{3} & 0
\end{pmatrix},
\qquad
S_y=\frac{1}{2i}
\begin{pmatrix}
0 & \sqrt{3} & 0 & 0\\
-\sqrt{3} & 0 & 2 & 0\\
0 & -2 & 0 & \sqrt{3}\\
0 & 0 & -\sqrt{3} & 0
\end{pmatrix}.
\end{equation}

For the decay $\frac{1}{2}^+\to\frac{3}{2}^++0^-$, the daughter density matrix $\rho_B$ has support only on the central $\pm1/2$ subspace (see Sec.~\ref{sub:320}), so that in the traces $\mathrm{Tr}(S_i\rho_B)$ only the $2\times2$ central block of $S_i$ contributes. Restricting $S_\pm$ to this subspace gives
\begin{equation}
S_+\big\vert_{\pm1/2}=
\begin{pmatrix}0 & 2\\ 0 & 0\end{pmatrix},
\qquad
S_-\big\vert_{\pm1/2}=
\begin{pmatrix}0 & 0\\ 2 & 0\end{pmatrix},
\end{equation}
and the restricted Cartesian operators are
\begin{align}
S_x\big\vert_{\pm1/2}
&=\tfrac12\,(S_++S_-)\big\vert_{\pm1/2}
=\begin{pmatrix}0 & 1\\ 1 & 0\end{pmatrix}
=\sigma_1\,,\notag\\
S_y\big\vert_{\pm1/2}
&=\tfrac{1}{2i}\,(S_+-S_-)\big\vert_{\pm1/2}
=\begin{pmatrix}0 & -i\\ i & 0\end{pmatrix}
=\sigma_2\,,\notag\\
S_z\big\vert_{\pm1/2}
&=\begin{pmatrix}1/2 & 0\\ 0 & -1/2\end{pmatrix}
=\tfrac12\,\sigma_3\,,
\end{align}
which is the reduction quoted in Sec.~\ref{sub:320}. In the vector-meson mode, however, one must use the full $4\times4$ spin matrices: coherences between the $\pm3/2$ and $\pm1/2$ states also contribute to transverse polarization, whereas the $\pm3/2$ diagonal populations contribute to the longitudinal component and to the normalization.

\section{Quadrupole and octupole polarization of the spin-$3/2$ daughter baryon}
\label{app:quadrupole}

As already emphasized in Sec.~\ref{sub:321}, the vector polarization $\vec{P}_B$ represents only the rank-1 multipole of the daughter's spin-density matrix, and a complete description of the spin-$3/2$ polarization additionally requires the rank-2 (quadrupole) and rank-3 (octupole) multipoles~\cite{Fano:1957,Doncel:1972,Zhang:2024}. We therefore collect here both of them for the decay $\frac{1}{2}^+\to\frac{3}{2}^++1^-$, which, together with the vector polarization, exhaust the ten independent real parameters of the tridiagonal density matrix of Sec.~\ref{sub:321}.

\subsection{Quadrupole (rank-2)}

The quadrupole observables are the expectation values of the five symmetric traceless operators~\cite{Fano:1957,Doncel:1972}
\begin{equation}
Q_{ij}\equiv\tfrac12\{S_i,S_j\}-\tfrac13\,S^2\,\delta_{ij}\,,\qquad S^2=S(S+1)=\tfrac{15}{4}\,,
\end{equation}
built from the spin-$3/2$ matrices of App.~\ref{app:subspace}. In the helicity basis $\lvert+\tfrac32\rangle,\lvert+\tfrac12\rangle,\lvert-\tfrac12\rangle,\lvert-\tfrac32\rangle$ the longitudinal operator is diagonal,
\begin{equation}
Q_{zz}=S_z^2-\tfrac54=\mathrm{diag}(1,-1,-1,1)\,,
\end{equation}
so that its expectation value, the alignment, measures the excess population of the $\lvert\pm\tfrac32\rangle$ states over the $\lvert\pm\tfrac12\rangle$ states~\cite{BESIII:2021}. The operators $Q_{xz}$ and $Q_{yz}$ connect adjacent helicities, whereas $Q_{xx}-Q_{yy}=S_x^2-S_y^2$ and $Q_{xy}$ connect helicities differing by $\pm2$. Since the density matrix $\rho_B$ of Sec.~\ref{sub:321} is tridiagonal, all entries with $\lvert\Delta\lambda_B\rvert=2$ vanish identically, only three of the five quadrupole expectation values are nonzero,
\begin{equation}
\langle Q_{xx}-Q_{yy}\rangle=\langle Q_{xy}\rangle=0\,.
\end{equation}

The alignment takes the form
\begin{equation}\label{eq:qalign}
\tau\equiv\langle Q_{zz}\rangle=\frac{\tau^{(0)}+\tau^{(1)}\,P_A\cos\theta}{1+\alpha\,P_A\cos\theta}\,,
\end{equation}
where $\alpha$ is the parent asymmetry of Eq.~\eqref{eq:alpha321} and
\begin{align}
\tau^{(0)}&=\frac{\lvert H_{+3/2,+1}\rvert^2+\lvert H_{-3/2,-1}\rvert^2-\lvert H_{+1/2,+1}\rvert^2-\lvert H_{+1/2,0}\rvert^2-\lvert H_{-1/2,0}\rvert^2-\lvert H_{-1/2,-1}\rvert^2}{\Sigma}\,,\\
\tau^{(1)}&=\frac{\lvert H_{+3/2,+1}\rvert^2+\lvert H_{+1/2,+1}\rvert^2-\lvert H_{+1/2,0}\rvert^2+\lvert H_{-1/2,0}\rvert^2-\lvert H_{-1/2,-1}\rvert^2-\lvert H_{-3/2,-1}\rvert^2}{\Sigma}\,.
\end{align}
Here $\tau^{(0)}$ is the intrinsic alignment, present even for an unpolarized parent ($P_A=0$), while $\tau^{(1)}$ is the alignment induced by the parent polarization.

The two transverse quadrupole components are governed by the outer coherences $(\rho_B)_{3/2,1/2}$ and $(\rho_B)_{-1/2,-3/2}$ alone. Defining the complex parameter
\begin{equation}\label{eq:chiB}
\chi_B\equiv\frac{\sqrt3}{\Sigma}\left(H_{+3/2,+1}H_{+1/2,+1}^*-H_{-1/2,-1}H_{-3/2,-1}^*\right),
\end{equation}
one finds
\begin{equation}\label{eq:qtrans}
\langle Q_{xz}\rangle=-\mathrm{Re}(\chi_B)\,\frac{P_A\sin\theta}{1+\alpha\,P_A\cos\theta}\,,\qquad
\langle Q_{yz}\rangle=+\mathrm{Im}(\chi_B)\,\frac{P_A\sin\theta}{1+\alpha\,P_A\cos\theta}\,.
\end{equation}
In contrast to the vector parameters $\gamma_B$ and $\beta_B$ of Eqs.~\eqref{eq:gammaB321} and~\eqref{eq:betaB321}, which mix all three coherences with the weights $\frac{2}{\sqrt3},\frac43,\frac{2}{\sqrt3}$, the quadrupole parameter $\chi_B$ isolates the outer coherences, those involving the $\lvert\pm\tfrac32\rangle$ states, and is insensitive to the central $(\rho_B)_{1/2,-1/2}$ coherence. Together, the trace, the three vector components $\vec{P}_B$, and the three quadrupole parameters $\tau$, $\mathrm{Re}(\chi_B)$, and $\mathrm{Im}(\chi_B)$ account for seven of the ten independent real parameters of $\rho_B$; the remaining three are the rank-3 (octupole) components, which we now derive.

\subsection{Octupole (rank-3)}

The octupole observables are the expectation values of the rank-3 irreducible tensor operators built from the spin-$3/2$ matrices, i.e., the symmetric operators orthogonal, under the trace inner product $\mathrm{Tr}(A^\dagger B)$, to the identity, to $\vec{S}$, and to all quadrupole operators $Q_{ij}$~\cite{Doncel:1972,Zhang:2024}. In the helicity basis the aligned (longitudinal) octupole is diagonal,
\begin{equation}
\mathcal O_{zzz}\equiv\frac{10}{3}\left(S_z^3-\frac{41}{20}S_z\right)=\mathrm{diag}(1,-3,3,-1)\,,
\end{equation}
so that its expectation value measures the skewness of the helicity population beyond the vector and quadrupole moments. The two transverse octupole operators connect adjacent helicities, exactly as $Q_{xz}$ and $Q_{yz}$ do,
\begin{equation}
\mathcal O_{xzz}=\frac12
\begin{pmatrix}
0 & \sqrt3 & 0 & 0\\
\sqrt3 & 0 & -3 & 0\\
0 & -3 & 0 & \sqrt3\\
0 & 0 & \sqrt3 & 0
\end{pmatrix},\qquad
\mathcal O_{yzz}=\frac1{2i}
\begin{pmatrix}
0 & \sqrt3 & 0 & 0\\
-\sqrt3 & 0 & -3 & 0\\
0 & 3 & 0 & \sqrt3\\
0 & 0 & -\sqrt3 & 0
\end{pmatrix}.
\end{equation}
Since $\rho_B$ of Sec.~\ref{sub:321} is tridiagonal, only these three octupole components are nonzero; the operators connecting helicities differing by $\pm2$ or $\pm3$ have vanishing expectation values.

The aligned octupole takes the form
\begin{equation}\label{eq:oalign}
\omega\equiv\langle \mathcal O_{zzz}\rangle=\frac{\omega^{(0)}+\omega^{(1)}\,P_A\cos\theta}{1+\alpha\,P_A\cos\theta}\,,
\end{equation}
where $\alpha$ is the parent asymmetry of Eq.~\eqref{eq:alpha321} and
\begin{align}
\omega^{(0)}&=\frac{\lvert H_{+3/2,+1}\rvert^2-3\lvert H_{+1/2,0}\rvert^2-3\lvert H_{+1/2,+1}\rvert^2+3\lvert H_{-1/2,0}\rvert^2+3\lvert H_{-1/2,-1}\rvert^2-\lvert H_{-3/2,-1}\rvert^2}{\Sigma}\,,\\
\omega^{(1)}&=\frac{\lvert H_{+3/2,+1}\rvert^2-3\lvert H_{+1/2,0}\rvert^2+3\lvert H_{+1/2,+1}\rvert^2-3\lvert H_{-1/2,0}\rvert^2+3\lvert H_{-1/2,-1}\rvert^2+\lvert H_{-3/2,-1}\rvert^2}{\Sigma}\,.
\end{align}
As for the quadrupole alignment, $\omega^{(0)}$ is the intrinsic octupole present even for an unpolarized parent ($P_A=0$), while $\omega^{(1)}$ is the octupole induced by the parent polarization.

The two transverse octupole components are governed by all three coherences of $\rho_B$. Defining the complex parameter
\begin{equation}\label{eq:chi3}
\chi_B^{(3)}\equiv\frac{\sqrt3\,H_{+3/2,+1}H_{+1/2,+1}^*-3\,H_{+1/2,0}H_{-1/2,0}^*+\sqrt3\,H_{-1/2,-1}H_{-3/2,-1}^*}{\Sigma}\,,
\end{equation}
one finds
\begin{equation}\label{eq:otrans}
\langle \mathcal O_{xzz}\rangle=-\mathrm{Re}(\chi_B^{(3)})\,\frac{P_A\sin\theta}{1+\alpha\,P_A\cos\theta}\,,\qquad
\langle \mathcal O_{yzz}\rangle=+\mathrm{Im}(\chi_B^{(3)})\,\frac{P_A\sin\theta}{1+\alpha\,P_A\cos\theta}\,.
\end{equation}
The three transverse observables thus weight the three coherences $(\rho_B)_{3/2,1/2}$, $(\rho_B)_{1/2,-1/2}$, and $(\rho_B)_{-1/2,-3/2}$ with mutually orthogonal coefficient vectors ($\bigl(\frac{2}{\sqrt3},\frac43,\frac{2}{\sqrt3}\bigr)$ for the vector, $\bigl(\sqrt3,0,-\sqrt3\bigr)$ for the quadrupole, and $\bigl(\sqrt3,-3,\sqrt3\bigr)$ for the octupole), so that the vector polarization of Sec.~\ref{sub:321}, the quadrupole of Eqs.~\eqref{eq:qalign} and~\eqref{eq:qtrans}, and the octupole above together exhaust the six real coherence parameters. Together with the trace and the three diagonal multipoles, all ten independent real parameters of the tridiagonal $\rho_B$ are thereby accounted for.

\subsection{Form-factor expressions}

The quadrupole and octupole parameters above can likewise be reduced to the partial-wave form-factor basis. Substituting the helicity amplitudes of Eqs.~\eqref{eq:H321a}--\eqref{eq:H321c} into the definitions of $\tau^{(0)}$, $\tau^{(1)}$, $\chi_B$, $\omega^{(0)}$, $\omega^{(1)}$, and $\chi_B^{(3)}$, with the shorthands $\widetilde C$, $\widetilde D$, $T_C$, $T_D$ and the normalization $\Sigma$ of Eqs.~\eqref{eq:tildef} and \eqref{eq:Sigma321}, one obtains
\begin{align}
\tau^{(0)}&=\frac{1}{\Sigma}\Big[2\bigl(Q_+\lvert C_1\rvert^2+Q_-\lvert D_1\rvert^2\bigr)-\tfrac{2}{3}\bigl(Q_+\lvert\widetilde C\rvert^2+Q_-\lvert\widetilde D\rvert^2\bigr)-\frac{1}{3m_B^2m_C^2}\bigl(Q_+\lvert T_C\rvert^2+Q_-\lvert T_D\rvert^2\bigr)\Big]\,,\\
\tau^{(1)}&=\frac{\sqrt{Q_+Q_-}}{\Sigma}\Big[-4\,\mathrm{Re}(C_1D_1^*)+\tfrac{4}{3}\,\mathrm{Re}(\widetilde C\widetilde D^*)+\frac{2}{3m_B^2m_C^2}\,\mathrm{Re}(T_CT_D^*)\Big]\,,\\
\omega^{(0)}&=\frac{\sqrt{Q_+Q_-}}{\Sigma}\Big[-4\,\mathrm{Re}(C_1D_1^*)-4\,\mathrm{Re}(\widetilde C\widetilde D^*)+\frac{2}{m_B^2m_C^2}\,\mathrm{Re}(T_CT_D^*)\Big]\,,\\
\omega^{(1)}&=\frac{1}{\Sigma}\Big[2\bigl(Q_+\lvert C_1\rvert^2+Q_-\lvert D_1\rvert^2\bigr)+2\bigl(Q_+\lvert\widetilde C\rvert^2+Q_-\lvert\widetilde D\rvert^2\bigr)-\frac{1}{m_B^2m_C^2}\bigl(Q_+\lvert T_C\rvert^2+Q_-\lvert T_D\rvert^2\bigr)\Big]\,.
\end{align}
The transverse quadrupole parameter $\chi_B$, which isolates the outer coherences, depends only on $C_1$, $C_2$, $D_1$, and $D_2$,
\begin{equation}
\chi_B=-\frac{2}{m_B\Sigma}\Big\{\sqrt{Q_+Q_-}\bigl[Q_+\mathrm{Re}(C_1D_2^*)-Q_-\mathrm{Re}(C_2D_1^*)\bigr]+i\,Q_+Q_-\bigl[\mathrm{Im}(C_1C_2^*)-\mathrm{Im}(D_1D_2^*)\bigr]\Big\}\,,
\end{equation}
whereas the octupole parameter $\chi_B^{(3)}$, which involves all three coherences, mixes the full form-factor set through $T_C$ and $T_D$,
\begin{equation}
\begin{aligned}
\chi_B^{(3)}=\frac{1}{\Sigma}\Bigg\{&2\Big[Q_+\mathrm{Re}(C_1\widetilde C^*)-Q_-\mathrm{Re}(D_1\widetilde D^*)\Big]-\frac{1}{2m_B^2m_C^2}\Big(Q_+\lvert T_C\rvert^2-Q_-\lvert T_D\rvert^2\Big)\\
&+i\,\sqrt{Q_+Q_-}\Big[4\,\mathrm{Im}(C_1D_1^*)-\frac{2Q_+}{m_B}\mathrm{Im}(C_1D_2^*)-\frac{2Q_-}{m_B}\mathrm{Im}(C_2D_1^*)\\
&\qquad-\frac{1}{m_B^2m_C^2}\mathrm{Im}(T_CT_D^*)\Big]\Bigg\}\,.
\end{aligned}
\end{equation}
The alignment coefficients $\tau^{(0)}$ and $\omega^{(1)}$ involve only squared moduli of the form factors, while $\tau^{(1)}$ and $\omega^{(0)}$ are pure $C_iD_j^*$ interference terms; the transverse parameters $\chi_B$ and $\chi_B^{(3)}$ each carry both a parity-conserving and a parity-violating part.

\bibliographystyle{apsrev4-2}
\bibliography{reference}

@article{Cheng:2024lsn,
    author = "Cheng, Hai-Yang and Xu, Fanrong and Zhong, Huiling",
    title = "{Hadronic weak decays of charmed baryons in the topological diagrammatic approach: An update}",
    eprint = "2410.04675",
    archivePrefix = "arXiv",
    primaryClass = "hep-ph",
    doi = "10.1103/PhysRevD.111.034011",
    journal = "Phys. Rev. D",
    volume = "111",
    number = "3",
    pages = "034011",
    year = "2025"
}

@article{Cheng:2025oyr,
    author = "Cheng, Hai-Yang and Xu, Fanrong and Zhong, Huiling",
    title = "{CP violation in hadronic weak decays of charmed baryons in the topological diagrammatic approach}",
    eprint = "2505.07150",
    archivePrefix = "arXiv",
    primaryClass = "hep-ph",
    doi = "10.1103/n8fk-v7r8",
    journal = "Phys. Rev. D",
    volume = "112",
    number = "5",
    pages = "054022",
    year = "2025"
}

@article{Bunce:1976,
    author = "Bunce, G. and Handler, R. and March, R. and Martin, P. and Pondrom, L. and Sheaff, M. and Heller, K. and Overseth, O. and Skubic, P. and Devlin, T. and Edelman, B. and Edwards, R. and Norem, J. and Schachinger, L. and Yamin, P.",
    title = "{$\Lambda^0$ Hyperon Polarization in Inclusive Production by 300-GeV Protons on Beryllium}",
    doi = "10.1103/PhysRevLett.36.1113",
    journal = "Phys. Rev. Lett.",
    volume = "36",
    pages = "1113--1116",
    year = "1976"
}

@article{Cheng:2018hwl,
    author = "Cheng, Hai-Yang and Kang, Xian-Wei and Xu, Fanrong",
    title = "{Singly Cabibbo-suppressed hadronic decays of $\Lambda_c^+$}",
    eprint = "1801.08625",
    archivePrefix = "arXiv",
    primaryClass = "hep-ph",
    doi = "10.1103/PhysRevD.97.074028",
    journal = "Phys. Rev. D",
    volume = "97",
    number = "7",
    pages = "074028",
    year = "2018"
}

@article{Cheng:1996cs,
    author = "Cheng, Hai-Yang",
    title = "{Nonleptonic weak decays of bottom baryons}",
    eprint = "hep-ph/9612223",
    archivePrefix = "arXiv",
    reportNumber = "IP-ASTP-06-96",
    doi = "10.1103/PhysRevD.56.2799",
    journal = "Phys. Rev. D",
    volume = "56",
    pages = "2799--2811",
    year = "1997",
    note = "[Erratum: Phys.Rev.D 99, 079901 (2019)]"
}

@article{Geng:2025wfi,
    author = "Geng, Chao-Qiang and Liu, Chia-Wei and Liu, Sheng-Lin",
    title = "{Two-body charmed baryon nonleptonic weak decays with decuplet baryon involving SU(3)$_{F}$ -breaking effects}",
    eprint = "2501.17237",
    archivePrefix = "arXiv",
    primaryClass = "hep-ph",
    doi = "10.1007/JHEP07(2025)151",
    journal = "JHEP",
    volume = "07",
    number = "2025",
    pages = "151",
    year = "2025"
}

@article{Geng:2023pkr,
    author = "Geng, Chao-Qiang and He, Xiao-Gang and Jin, Xiang-Nan and Liu, Chia-Wei and Yang, Chang",
    title = "{Complete determination of SU(3)F amplitudes and strong phase in {\ensuremath{\Lambda}}c+{\textrightarrow}{\ensuremath{\Xi}}0K+}",
    eprint = "2310.05491",
    archivePrefix = "arXiv",
    primaryClass = "hep-ph",
    doi = "10.1103/PhysRevD.109.L071302",
    journal = "Phys. Rev. D",
    volume = "109",
    number = "7",
    pages = "L071302",
    year = "2024"
}

@article{Lee:1957qs,
    author = "Lee, T. D. and Yang, Chen-Ning",
    title = "{General Partial Wave Analysis of the Decay of a Hyperon of Spin 1/2}",
    doi = "10.1103/PhysRev.108.1645",
    journal = "Phys. Rev.",
    volume = "108",
    pages = "1645--1647",
    year = "1957"
}

@article{Jacob:1959at,
    author = "Jacob, M. and Wick, G. C.",
    title = "{On the General Theory of Collisions for Particles with Spin}",
    doi = "10.1006/aphy.2000.6022",
    journal = "Annals Phys.",
    volume = "7",
    pages = "404--428",
    year = "1959"
}

@inproceedings{Haber:1994pe,
    author = "Haber, Howard E.",
    title = "{Spin formalism and applications to new physics searches}",
    booktitle = "{21st Annual SLAC Summer Institute on Particle Physics: Spin Structure in High-energy Processes (School: 26 Jul - 3 Aug, Topical Conference: 4-6 Aug) (SSI 93)}",
    eprint = "hep-ph/9405376",
    archivePrefix = "arXiv",
    reportNumber = "SCIPP-93-49, NSF-ITP-94-30",
    pages = "231--272",
    month = "4",
    year = "1994"
}

@article{Chung:1997jn,
    author = "Chung, Suh-Urk",
    title = "{Techniques of amplitude analysis for two-pseudoscalar systems}",
    doi = "10.1103/PhysRevD.56.7299",
    journal = "Phys. Rev. D",
    volume = "56",
    pages = "7299--7316",
    year = "1997"
}

@techreport{Chung:2007nn,
    author = "Chung, Suh-Urk",
    title = "{Spin formalisms (updated version)}",
    reportNumber = "BNL-QGS-02-0900",
    institution = "Brookhaven National Laboratory",
    year = "2008"
}

@article{Fano:1957,
    author = "Fano, U.",
    title = "{Description of States in Quantum Mechanics by Density Matrix and Operator Techniques}",
    doi = "10.1103/RevModPhys.29.74",
    journal = "Rev. Mod. Phys.",
    volume = "29",
    pages = "74--93",
    year = "1957"
}

@article{Doncel:1972,
    author = "Doncel, M. G. and Michel, L. and Minnaert, P.",
    title = "{Rigorous spin tests from usual strong decays}",
    doi = "10.1016/0550-3213(72)90321-5",
    journal = "Nucl. Phys. B",
    volume = "38",
    pages = "477--528",
    year = "1972"
}

@article{BESIII:2021,
    collaboration = "BESIII",
    author = "Ablikim, M. and others",
    title = "{Model-Independent Determination of the Spin of the $\Omega^-$ and Its Polarization Alignment in $\psi(3686)\to\Omega^-\bar{\Omega}^+$}",
    eprint = "2007.03679",
    archivePrefix = "arXiv",
    primaryClass = "hep-ex",
    doi = "10.1103/PhysRevLett.126.092002",
    journal = "Phys. Rev. Lett.",
    volume = "126",
    number = "9",
    pages = "092002",
    year = "2021"
}

@article{Zhang:2024,
    author = "Zhang, Zhe and Song, Jiao Jiao and Zhou, Ya-jin",
    title = "{Refined analysis of $\Omega^-\bar{\Omega}^+$ polarization in electron-positron annihilation process}",
    eprint = "2312.04363",
    archivePrefix = "arXiv",
    primaryClass = "hep-ph",
    doi = "10.1103/PhysRevD.109.036005",
    journal = "Phys. Rev. D",
    volume = "109",
    number = "3",
    pages = "036005",
    year = "2024"
}

@article{Zeng:2025,
    author = "Zeng, Shuge and Xu, Fanrong and Gu, Yu",
    title = "{The benchmark mode $\Omega_c \to \Omega^-\pi^+$ and its related processes}",
    eprint = "2406.02097",
    archivePrefix = "arXiv",
    primaryClass = "hep-ph",
    doi = "10.1140/epjc/s10052-025-13886-8",
    journal = "Eur. Phys. J. C",
    volume = "85",
    number = "2",
    pages = "184",
    year = "2025"
}

@book{Varshalovich:1988,
    author = "Varshalovich, D. A. and Moskalev, A. N. and Khersonskii, V. K.",
    title = "{Quantum Theory of Angular Momentum}",
    publisher = "World Scientific",
    address = "Singapore",
    year = "1988",
    doi = "10.1142/0270",
    isbn = "9789971501075"
}

@article{BESIII:2022,
    collaboration = "BESIII",
    author = "Ablikim, M. and others",
    title = "{Precise Measurements of Decay Parameters and CP Asymmetry with Entangled $\Lambda$-$\bar{\Lambda}$ Pairs}",
    eprint = "2204.11058",
    archivePrefix = "arXiv",
    primaryClass = "hep-ex",
    doi = "10.1103/PhysRevLett.129.131801",
    journal = "Phys. Rev. Lett.",
    volume = "129",
    number = "13",
    pages = "131801",
    year = "2022"
}

@article{LHCb:2013,
    collaboration = "LHCb",
    author = "Aaij, R. and others",
    title = "{Measurements of the $\Lambda_b^0\to J/\psi\Lambda$ decay amplitudes and the $\Lambda_b^0$ polarisation in $pp$ collisions at $\sqrt{s}=7$ TeV}",
    eprint = "1302.5578",
    archivePrefix = "arXiv",
    primaryClass = "hep-ex",
    doi = "10.1016/j.physletb.2013.05.041",
    journal = "Phys. Lett. B",
    volume = "724",
    number = "1-3",
    pages = "27",
    year = "2013"
}

@article{BESIII:2019,
    collaboration = "BESIII",
    author = "Ablikim, M. and others",
    title = "{Polarization and entanglement in baryon--antibaryon pair production in electron--positron annihilation}",
    eprint = "1808.08917",
    archivePrefix = "arXiv",
    primaryClass = "hep-ex",
    doi = "10.1038/s41567-019-0494-8",
    journal = "Nature Phys.",
    volume = "15",
    number = "7",
    pages = "631--634",
    year = "2019"
}

@book{Leader:2001,
    author = "Leader, Elliot",
    title = "{Spin in Particle Physics}",
    publisher = "Cambridge University Press",
    address = "Cambridge, UK",
    series = "Cambridge Monographs on Particle Physics, Nuclear Physics and Cosmology",
    volume = "15",
    doi = "10.1017/9781009402040",
    year = "2001"
}

@article{Ohlsen:1972,
    author = "Ohlsen, Gerald G.",
    title = "{Polarization transfer and spin correlation experiments in nuclear physics}",
    doi = "10.1088/0034-4885/35/2/305",
    journal = "Rept. Prog. Phys.",
    volume = "35",
    number = "2",
    pages = "717--801",
    year = "1972"
}

\end{document}